\documentclass[11pt,a4paper]{article}

\usepackage[T1]{fontenc}
\usepackage{lmodern}
\usepackage[utf8]{inputenc}
\usepackage[margin=1in]{geometry}
\usepackage{amsmath,amssymb,amsfonts,amsthm,mathtools}
\usepackage{graphicx}
\usepackage{booktabs}
\usepackage{enumitem}
\usepackage[expansion=false]{microtype}
\usepackage{tikz}
\usetikzlibrary{arrows.meta}
\usepackage{xurl}
\usepackage[hidelinks,unicode=true]{hyperref}
\hypersetup{
  pdftitle={Polynomial-Deficit Upper Bounds for General Congruent Packings of Regular d-Simplices and Non-Tiling Polytopes},
  pdfauthor={Yang Jiao and William Shan},
  pdfkeywords={Congruent packing, Regular simplices, Non-tiling polytopes, Dihedral angular deficit, Spherical-cap descent, Interval arithmetic}
}

\theoremstyle{plain}
\newtheorem{theorem}{Theorem}[section]
\newtheorem{proposition}[theorem]{Proposition}
\newtheorem{lemma}[theorem]{Lemma}
\newtheorem{corollary}[theorem]{Corollary}

\theoremstyle{remark}
\newtheorem{remark}[theorem]{Remark}

\theoremstyle{definition}

\numberwithin{equation}{section}

\newcommand{\R}{\mathbb{R}}
\newcommand{\Z}{\mathbb{Z}}
\newcommand{\Q}{\mathbb{Q}}
\newcommand{\vol}{\operatorname{vol}}
\newcommand{\conv}{\operatorname{conv}}
\newcommand{\aff}{\operatorname{aff}}
\newcommand{\Int}{\operatorname{int}}
\newcommand{\tr}{\operatorname{tr}}

\newcommand{\one}{\mathbf{1}}
\newcommand{\CodeRepoURL}{\url{https://github.com/mathMagicOPS/simplex-packing-code}}

\title{Polynomial-Deficit Upper Bounds for General Congruent Packings of Regular $d$-Simplices and Non-Tiling Polytopes}

\author{Yang Jiao\thanks{Corresponding author: yang.jiao.2@asu.edu}\phantom{\textsuperscript{*}}\textsuperscript{1,\,2} and William Shan\thanks{Corresponding author: wshan5625@gmail.com}\phantom{\textsuperscript{\dag}}\textsuperscript{3}\\[0.8em]
\normalsize $^{1}$Materials Science and Engineering, Arizona State University, Tempe, AZ 85287, USA\\
\normalsize $^{2}$Department of Physics, Arizona State University, Tempe, AZ 85287, USA\\
\normalsize $^{3}$Hamilton High School, Chandler, AZ 85248, USA}
\date{December 2026}

\begin{document}

\maketitle

\begin{abstract}
We prove that every congruent packing $\mathcal{P}$ of regular $d$-simplices in $\R^d$ with $d \ge 4$ has upper density $\bar{\delta}(\mathcal{P}) \le (1 + \kappa_d)^{-1} < 1$, where $\kappa_d \ge 10^{-21}d^{-2}(\ln(e d))^{-5}$, and in low dimensions $d = 4, 5, 6$ a multi-radius discrete-sphere refinement certifies $\kappa_4 \ge 1.9558\times 10^{-10}$, $\kappa_5 \ge 6.1575\times 10^{-11}$, and $\kappa_6 \ge 2.6964\times 10^{-11}$. The packing may be aperiodic and the simplices may be rotated arbitrarily. This extends to higher dimensions the theorem of Gravel, Elser, and Kallus~\cite{GravelElserKallus2011} for tetrahedra. The proof rests on a general result: if a compact convex $d$-polytope with $d \ge 3$ has a $(d-2)$-dimensional ridge whose dihedral angle is incompatible with tiling, then its congruent packing density is less than $1$. Consequently, every regular convex polytope in dimension $d \ge 3$ either tiles space or has congruent packing density less than $1$. This settles the cross-polytopes $B_1^5$ and $B_1^6$ and the $4$-dimensional $120$-cell and $600$-cell. For simplices, we avoid the exponential loss in $d$ of a direct extension of the three-dimensional argument. We first obtain a deficit of order $d^{-6}(\ln d)^{-1}$ from disjoint wedge tubes around all ridges, Steiner exclusion of the $(d-3)$-skeleton, and a spherical-cap descent, and sharpen $d = 4, 5, 6$ by a factor of $2.8\text{--}4.2\times 10^6$ via exact $2$-plane spherical marginals and a six-radius discrete-sphere Lagrangian branch-and-bound. A finer analysis of the descent then improves the asymptotic rate to $d^{-2}(\ln d)^{-5}$. We also show that probing faces of codimension $k \ge 3$ gives strictly weaker rates, of order $d^{-1-k/2}$, construct an explicit cluster of $\frac{d^2+3d+4}{2}$ simplices whose residual sliver has exactly computed volume, and describe three obstructions to proving $\limsup_{d\to\infty}\delta_{\mathrm{cong}}(\Delta^d) < 1$.

\medskip
\noindent\textbf{Keywords:} Congruent packing, Regular simplices, Non-tiling polytopes, Dihedral angular deficit, Spherical-cap descent, Interval arithmetic.\\
\noindent\textbf{MSC 2020:} 52C17, 52B11, 52A38, 65G20.
\end{abstract}

\section{Introduction}
\label{sec:p4_intro}

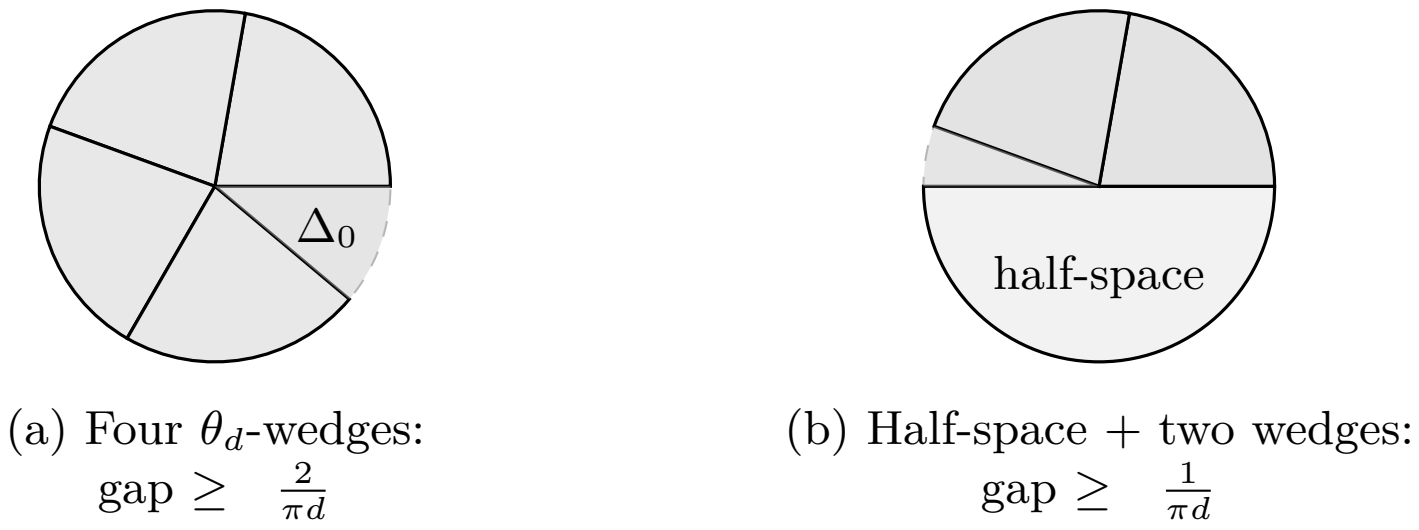
\begin{figure}[htbp]
\centering
\begin{tikzpicture}[scale=0.86, every node/.style={font=\footnotesize}]
  \begin{scope}[shift={(0,0)}]
    \draw[gray!60, dashed] (0,0) circle (1.35);
    \foreach \a in {0, 80, 160, 240} {
      \fill[gray!18, draw=black, semithick] (0,0) -- (\a:1.35) arc (\a:\a+80:1.35) -- cycle;
    }
    \fill[gray!45, opacity=0.45] (0,0) -- (320:1.35) arc (320:360:1.35) -- cycle;
    \node at (340:0.92) {$\Delta_0$};
    \node[align=center, text width=4.6cm, anchor=north] at (0, -1.55) {(a) Four $\theta_d$-wedges:\\gap $\ge \frac{2}{\pi d}$};
  \end{scope}
  \begin{scope}[shift={(6.8,0)}]
    \draw[gray!60, dashed] (0,0) circle (1.35);
    \fill[gray!10, draw=black, semithick] (0,0) -- (180:1.35) arc (180:360:1.35) -- cycle;
    \fill[gray!22, draw=black, semithick] (0,0) -- (0:1.35) arc (0:80:1.35) -- cycle;
    \fill[gray!22, draw=black, semithick] (0,0) -- (80:1.35) arc (80:160:1.35) -- cycle;
    \fill[gray!45, opacity=0.45] (0,0) -- (160:1.35) arc (160:180:1.35) -- cycle;
    \node at (270:0.7) {half-space};
    \node[align=center, text width=4.8cm, anchor=north] at (0, -1.55) {(b) Half-space + two wedges:\\gap $\ge \frac{1}{\pi d}$};
  \end{scope}
\end{tikzpicture}
\caption{Local angular deficit in the $2$-plane normal to a $(d-2)$-ridge ($d \ge 4$, $\theta_d = \arccos(1/d) \in (\frac{\pi}{3}, \frac{\pi}{2})$).}
\label{fig:p4_ridge}
\end{figure}

For which convex bodies $K \subset \R^d$ can congruent copies of $K$ be packed with density arbitrarily close to $1$? If $K$ tiles $\R^d$, the answer is clearly yes. If $K$ does not tile, one expects the density to be bounded away from $1$, but this is difficult to prove. For translative packings of regular simplices, the Rogers--Shephard inequality~\cite{RogersShephard1957} gives the exponentially small bound $\delta_T(\Delta^d) \le 2^d/\binom{2d}{d} \sim \sqrt{\pi d}\,2^{-d}$. The unconstrained congruent problem is substantially harder. Arbitrary rotations in $\mathrm{O}(d)$ and non-periodic translations are allowed, and neighboring simplices can meet along facets, ridges, or lower-dimensional faces in continuously varying configurations. In $\R^3$, Gravel, Elser, and Kallus~\cite{GravelElserKallus2011} proved $\delta_{\mathrm{cong}}(\Delta^3) \le 1 - 2.6 \times 10^{-25}$ and $\delta_{\mathrm{cong}}(B_1^3) \le 1 - 1.4 \times 10^{-12}$. They examine small balls around edges, where the dihedral angle $\theta_3 = \arccos(1/3)$ forbids local tiling (Figure~\ref{fig:p4_ridge}). In higher dimensions, Fejes T\'oth, Fodor, and V\'igh~\cite{FejesTothFodorVigh2015} proved $\delta_{\mathrm{cong}}(B_1^d) < 1$ for $d \ge 7$, leaving $d = 5, 6$ open. For $\Delta^d$ with $d \ge 4$, however, a direct extension of~\cite{GravelElserKallus2011} by Vitali covering loses factors that are exponential in $d$.

In this paper we prove an explicit polynomial-deficit bound for $\Delta^d$ in every dimension $d \ge 4$, together with a general non-tiling theorem for convex polytopes.

\subsection{Background and previous work}

In dimension $3$, the densest known packing of regular tetrahedra has density $\frac{4000}{4671} \approx 0.856348$~\cite{ConwayTorquato2006, HajiAkbariEtAl2009, TorquatoJiao2009, TorquatoJiao2010, KallusElserGravel2010, ChenEngelGlotzer2010}. It was an open question whether tetrahedra can pack arbitrarily close to density $1$ until Gravel, Elser, and Kallus~\cite{GravelElserKallus2011} proved the bounds quoted above. Their argument places a small ball around each edge of a tetrahedron. The dihedral angle $\theta_3 = \arccos(1/3) \approx 70.53^\circ$ prevents four or five wedges from filling the full angle $2\pi$ around an edge without leaving a gap. Consequently, whenever neighboring tetrahedra approach density $1$, such a ball must contain a definite fraction of empty space.

Several recent preprints, not yet refereed, announce much larger deficits in dimension $3$. These include $\delta_{\mathrm{cong}}(\Delta^3) \le 1 - 5\times 10^{-8}$, obtained from a rational series of positive terms~\cite{ZhangYang2026}, and $1 - 1.94\times 10^{-7}$~\cite{Zhang2026Tetra}. Bounds for octahedra, dodecahedra, and icosahedra have been announced as well, using multi-spin $\mathrm{SE}(3)$ harmonic analysis~\cite{Xiang2026, Houlberg2026}. All of these results are specific to $d = 3$.

In higher dimensions, the regular cross-polytopes $B_1^d$ have dihedral angle $\theta_d = \arccos(\frac{2}{d}-1)$. Fejes T\'oth, Fodor, and V\'igh~\cite{FejesTothFodorVigh2015} proved $\delta_{\mathrm{cong}}(B_1^d) < 1$ for all $d \ge 7$, leaving $d = 5, 6$ open ($B_1^4$ tiles $\R^4$). For regular simplices $\Delta^d$ with $d \ge 4$, a direct extension of the Vitali-covering argument of~\cite{GravelElserKallus2011} suffers exponential losses in $d$. Before the present work, neither the qualitative inequality $\delta_{\mathrm{cong}}(\Delta^d) < 1$ nor any bound with polynomial deficit was known for any $d \ge 4$.

Our method also clarifies the relation between \emph{translative} non-tiling, which is governed by the Venkov--McMullen theorem~\cite{Venkov1954, McMullen1980}, and \emph{congruent} non-tiling. Theorem~\ref{thm:p4_general_polytope} below shows that a polytope with a ridge satisfying $\Delta_{\mathrm{loc}}(K; R) > 0$ cannot be packed with density arbitrarily close to $1$, even when arbitrary rotations and aperiodic arrangements are allowed. For regular convex polytopes this gives a complete dichotomy in every dimension $d \ge 3$ (Corollary~\ref{cor:p4_regular_polytopes}). In particular, it settles the cross-polytopes $B_1^5$ and $B_1^6$, which were left open in~\cite{FejesTothFodorVigh2015}, and the $120$-cell and the $600$-cell.

For $\Delta^d$ we need quantitative control, which we obtain in two stages. In the first stage we avoid exponential losses by combining pairwise disjoint wedge tubes around shrunk ridges, Steiner exclusion of the $(d-3)$-skeleton~\cite{Schneider2014, Gruber2007}, and Hoffman's error bound~\cite{Hoffman1952} for proximity to the skeleton. This yields a deficit of order $d^{-6}(\ln d)^{-1}$. In the second stage we refine the spherical-cap descent using a change-of-measure bound for distant neighbors, Farkas's lemma~\cite{Farkas1902}, and Chebyshev interpolation. This improves the deficit to the codimension-$2$ floor $\kappa_d \ge 10^{-21}d^{-2}(\ln(e d))^{-5}$, valid for all $d \ge 4$. Table~\ref{tab:p4_context} summarizes the known upper bounds on congruent packing densities for regular polytopes.

\begin{table}[htbp]
\centering
\caption{Summary of upper bounds $\bar{\delta}(\mathcal{P}) \le (1 + \kappa)^{-1}$ on unconstrained congruent packing densities $\delta_{\mathrm{cong}}(K)$.}\label{tab:p4_context}
\footnotesize
\begin{tabular}{@{}lll@{}}
\toprule
Body $K$ & Deficit / bound $\delta_{\mathrm{cong}}(K) \le$ & Source \\
\midrule
$\Delta^3$ & $1 - 2.6 \times 10^{-25}$ & Gravel--Elser--Kallus~\cite{GravelElserKallus2011} \\
$\Delta^3$ & $1 - 5 \times 10^{-8}$$^{\dagger}$ & Zhang--Yang~\cite{ZhangYang2026} \\
$\Delta^3$ & $1 - 1.94 \times 10^{-7}$$^{\dagger}$ & Zhang~\cite{Zhang2026Tetra} \\
$B_1^3$ & $1 - 1.4 \times 10^{-12}$ & Gravel--Elser--Kallus~\cite{GravelElserKallus2011} \\
$B_1^3$ & $0.995449115$$^{\dagger}$ & Xiang~\cite{Xiang2026} \\
$B_1^3$ & $0.979959080$$^{\dagger}$ & Houlberg~\cite{Houlberg2026} \\
Regular dodecahedron & $0.954935584$$^{\dagger}$ & Houlberg~\cite{Houlberg2026} \\
Regular icosahedron & $0.893429405$$^{\dagger}$ & Houlberg~\cite{Houlberg2026} \\
$B_1^d$ ($d \ge 7$) & $< 1$ (explicitly bounded) & Fejes T\'oth--Fodor--V\'igh~\cite{FejesTothFodorVigh2015} \\
$B_1^5, B_1^6$, 120-cell, 600-cell & $< 1$ (universal dihedral deficit) & Corollary~\ref{cor:p4_regular_polytopes} \\
$\Delta^4$ & $(1 + 1.9558 \times 10^{-10})^{-1}$ & Theorem~\ref{thm:p4_multiradius_d456} \\
$\Delta^5, \Delta^6$ & $(1 + 6.1575\times 10^{-11})^{-1},\ (1 + 2.6964\times 10^{-11})^{-1}$ & Theorem~\ref{thm:p4_multiradius_d456} \\
$\Delta^d$ ($\forall\, d \ge 4$) & $(1 + 10^{-21} d^{-2} (\ln(e d))^{-5})^{-1}$ & Theorem~\ref{thm:p4_main_d2} \\
$\Delta^{100}, \Delta^{1000}, \Delta^{5000}$ & $\kappa \ge 3.32\times 10^{-24},\ 1.44\times 10^{-25},\ 1.67\times 10^{-26}$ & Theorem~\ref{thm:p4_main_d2} \\
\bottomrule
\end{tabular}

\smallskip
\parbox{0.95\linewidth}{\scriptsize $^{\dagger}$\,Claimed in unrefereed preprints (December 2026); not independently verified here and not used anywhere in this paper. None of these concern $d \ge 4$.}
\end{table}

\subsection{Main results}

Given a congruent packing $\mathcal{P} = \{K_i\}_{i\in I}$ of a compact convex body $K \subset \R^d$ (meaning $K_i = g_i K$ for $g_i \in \mathrm{O}(d) \ltimes \R^d$ with pairwise disjoint interiors), its upper density is
\[
\bar{\delta}(\mathcal{P}) := \limsup_{L\to\infty}\frac{\vol_d\bigl([-L, L]^d \cap \bigcup_{i\in I} K_i\bigr)}{(2L)^d},
\]
and $\delta_{\mathrm{cong}}(K) := \sup_{\mathcal{P}} \bar{\delta}(\mathcal{P})$ is the congruent packing density of $K$. We prove two main results. The first is a quantitative bound, with polynomial deficit, for regular simplices in every dimension $d \ge 4$. The second is a qualitative non-tiling theorem for arbitrary convex polytopes.

\begin{theorem}[Codimension-$2$ polynomial-deficit upper bound for regular simplices]
\label{thm:p4_main_d2}
For every $d \ge 4$ and every congruent packing $\mathcal{P}$ of regular $d$-simplices in $\R^d$,
\[
\bar{\delta}(\mathcal{P}) \le \frac{1}{1 + \kappa_d},
\qquad\text{where}\qquad
\kappa_d \ge \frac{10^{-21}}{d^2(\ln(e d))^5} \qquad (\forall\, d \ge 4).
\]
Moreover, in low dimensions $d = 4, 5, 6$, the multi-radius discrete-sphere refinement of Theorem~\ref{thm:p4_multiradius_d456} certifies $\kappa_4 \ge 1.955805788 \times 10^{-10}$, $\kappa_5 \ge 6.157491193 \times 10^{-11}$, and $\kappa_6 \ge 2.696412478 \times 10^{-11}$ (improving Proposition~\ref{prop:p4_d6}'s single-ball $50$-digit bounds $\kappa_4 \ge 4.679 \times 10^{-17}$, $\kappa_5 \ge 2.182 \times 10^{-17}$, $\kappa_6 \ge 7.535 \times 10^{-18}$ by $2.8\text{--}4.2 \times 10^6\times$), while $50$-digit interval arithmetic on Section~\ref{sec:p4_d2} certifies $\kappa_{100} \ge 3.3227 \times 10^{-24}$, $\kappa_{200} \ge 1.2508 \times 10^{-24}$, $\kappa_{500} \ge 3.6256 \times 10^{-25}$, $\kappa_{1000} \ge 1.4427 \times 10^{-25}$, and $\kappa_{5000} \ge 1.6683 \times 10^{-26}$.
\end{theorem}

\begin{theorem}[Universal non-tiling dihedral-deficit theorem for convex $d$-polytopes]
\label{thm:p4_general_polytope}
Let $K \subset \R^d$ ($d \ge 3$) be a compact convex $d$-polytope ($\vol_d(K) > 0$) with distinct $(d-2)$-dihedral angles $\Theta_K = \{\theta_1, \dots, \theta_M\} \subset (0, \pi)$ and $\theta_{\min} := \min_m \theta_m > 0$. Suppose $K$ possesses at least one $(d-2)$-ridge $R$ of dihedral angle $\theta_R \in \Theta_K$ such that $1 - \frac{\theta_R}{2\pi}$ is not representable as $\frac{a}{2} + \sum_{m=1}^M b_m\frac{\theta_m}{2\pi}$ with $a, b_m \in \Z_{\ge 0}$, i.e.,
\begin{multline*}
\Delta_{\mathrm{loc}}(K; R)
:= \min\biggl\{\, 1 - \frac{\theta_R}{2\pi} - \frac{a}{2} - \sum_{m=1}^M b_m\frac{\theta_m}{2\pi}
\;:\; \\
a, b_m \in \Z_{\ge 0},\; \frac{\theta_R}{2\pi} + \frac{a}{2} + \sum_{m=1}^M b_m\frac{\theta_m}{2\pi} \le 1 \,\biggr\} > 0.
\end{multline*}
Then there exists $\kappa(K) > 0$ depending only on $K$ such that every congruent packing $\mathcal{P} = \{K_i\}_{i\in I}$ of $K$ in $\R^d$ satisfies $\bar{\delta}(\mathcal{P}) \le (1 + \kappa(K))^{-1} < 1$.
\end{theorem}

\begin{corollary}[Complete regular-polytope dihedral-deficit dichotomy]
\label{cor:p4_regular_polytopes}
For every regular convex $d$-polytope $K \subset \R^d$ ($d \ge 3$), $\Delta_{\mathrm{loc}}(K; R) > 0$ holds if and only if $K$ does not tile $\R^d$. In particular, Theorem~\ref{thm:p4_general_polytope} yields $\delta_{\mathrm{cong}}(K) < 1$ uniformly for:
\begin{itemize}
\item all regular $d$-simplices $\Delta^d$ ($d \ge 3$, $\theta = \arccos(1/d)$);
\item all regular cross-polytopes $B_1^d$ with $d = 3$ ($\Delta_{\mathrm{loc}} \approx 0.08774$) and $d \ge 5$ ($\theta = \arccos(\frac{2}{d} - 1) \in (\frac{2\pi}{3}, \pi)$), closing $d \in \{5, 6\}$ alongside $d \ge 7$~\cite{FejesTothFodorVigh2015};
\item the $3$D dodecahedron ($\Delta_{\mathrm{loc}} \approx 0.02862$) and icosahedron ($\Delta_{\mathrm{loc}} \approx 0.11614$);
\item the $4$D $120$-cell ($\theta = \frac{4\pi}{5}$, $\Delta_{\mathrm{loc}} = \frac{1}{10}$) and $600$-cell ($\theta = \arccos(-\frac{1+3\sqrt{5}}{8})$, $\Delta_{\mathrm{loc}} \approx 0.04312$).
\end{itemize}
Conversely, $\Delta_{\mathrm{loc}} = 0$ holds precisely for the three tiling families: cubes $Q^d$ ($\theta = \frac{\pi}{2}$), $B_1^4$ ($16$-cell, $\theta = \frac{2\pi}{3}$), and the $24$-cell ($\theta = \frac{2\pi}{3}$). More generally, the same proof gives $\bar{\delta}(\mathcal{P}) < 1$ for any multi-shape congruent packing from a finite polytope family $\mathcal{K} = \{K^{(1)}, \dots, K^{(s)}\}$ whenever $K^{(1)}$ has positive upper density and a ridge $R$ obeying $\Delta_{\mathrm{loc}}(\mathcal{K}; R) > 0$ against the combined dihedral-angle set $\Theta_{\mathcal{K}}$.
\end{corollary}

\subsection{Organization of the paper}

Section~\ref{sec:p4_universal} proves Theorem~\ref{thm:p4_general_polytope} and Corollary~\ref{cor:p4_regular_polytopes}. We present this first because it contains, without quantitative constants, all the geometric ingredients used later. Section~\ref{sec:p4_d6} develops the quantitative machinery for simplices and proves a baseline bound of order $d^{-6}(\ln d)^{-1}$ (Proposition~\ref{prop:p4_d6}). This bound already gives Theorem~\ref{thm:p4_main_d2} for $4 \le d \le 99$, together with the certified constants for small $d$. In Section~\ref{sec:p4_d2} we remove the four polynomial losses in the descent for $d \ge 100$, which completes the proof of Theorem~\ref{thm:p4_main_d2}. Section~\ref{sec:p4_barriers} shows that probing faces of codimension $k \ge 3$ gives strictly weaker rates, constructs an explicit $2$-shell reflection cluster $\mathcal{C}_2$, and discusses obstructions to proving $\limsup_{d\to\infty}\delta_{\mathrm{cong}}(\Delta^d) < 1$. The interval-arithmetic verification scripts are available at \CodeRepoURL.

\section{Preliminaries}

\subsection{Notations}

Throughout, $\Delta^d \subset \R^d$ ($d \ge 4$) denotes the regular $d$-simplex with unit edge length. Its altitude is $h_d = \sqrt{\frac{d+1}{2d}}$, its volume is $\vol_d(\Delta^d) = \frac{\sqrt{d+1}}{d!\,2^{d/2}}$, and its dihedral angle is $\theta_d = \arccos(1/d) \in (\frac{\pi}{3}, \frac{\pi}{2})$. We write $w_d := \frac{\theta_d}{2\pi} \in [0.209784, \frac{1}{4})$ for the normalized wedge fraction and define the angular deficits
\[
\operatorname{gap}_1(d) := \frac{1}{2} - 2w_d = \frac{\arcsin(1/d)}{\pi} \ge \frac{1}{\pi d},
\qquad
\Delta_0(d) := 1 - 4w_d = 2\operatorname{gap}_1(d) \ge \frac{2}{\pi d}.
\]
Write $\beta_m := \vol_m(B_m(1)) = \pi^{m/2}/\Gamma(\frac{m}{2}+1)$ for the volume of the unit $m$-ball (with $\beta_0 = 1$). Then $\beta_{d-2}/\beta_d = d/(2\pi)$, and by log-convexity of the Gamma function (Gautschi's inequality),
\[
\sqrt{\frac{m}{2\pi}} < \frac{\beta_{m-1}}{\beta_m} < \sqrt{\frac{m+1}{2\pi}} \qquad (\forall\, m \ge 1).
\]
Set $C_d := \beta_{d-1}/\beta_d < \sqrt{\frac{d+1}{2\pi}} \le \sqrt{\frac{5}{8\pi}}\sqrt{d} < 0.44604\sqrt{d}$ (for $d \ge 4$), $s_{\mathrm{half}}(d) := \sqrt{\frac{d-1}{2d}}$, and for any measurable set $E \subset \R^d$, $x \in \R^d$, and $r > 0$, define the normalized ball density
\[
\phi_x(E, r) := \frac{\vol_d\bigl(E \cap B_d(x, r)\bigr)}{\beta_d r^d}
\]
(omitting the subscript $x$ when $x = \mathbf{0}$). Each simplex $\Delta_j = \bigcap_{m=0}^d H_{j,m}$ is written as the intersection of closed half-spaces $H_{j,m} = \{y \in \R^d : n_{j,m}\cdot(y - p_{j,m}) \le 0\}$ with outward unit normals $n_{j,m}$ satisfying $n_{j,a}\cdot n_{j,b} = -1/d$ ($a \neq b$) and barycentric coordinates $\lambda_m(y) = h_d^{-1}\operatorname{dist}(y, \partial H_{j,m})$ on $\Delta_j$.

For $t \in (0, 1]$, the normalized spherical-cap volume $f_d(t) := \phi(\{u_1 \ge t\}, 1) = C_d\int_t^1 (1 - u^2)^{(d-1)/2}\,du$ obeys the elementary tail bound
\begin{equation}
f_d(t)
\le \frac{C_d}{t}\int_t^1 u(1 - u^2)^{(d-1)/2}\,du
= \frac{C_d}{(d + 1)t}\,(1 - t^2)^{(d+1)/2}
< \frac{1}{\sqrt{2\pi(d + 1)}\,t}\,e^{-(d+1)t^2/2},
\label{eq:p4_cap}
\end{equation}
using $1 \le u/t$ on $[t, 1]$, $1 - t^2 \le e^{-t^2}$, and $C_d < \sqrt{(d+1)/(2\pi)}$ (extending $f_d(t) := 0$ for $t \ge 1$).

\subsection{Classical results}
\label{sec:p4_classical}

We use the following classical results in Sections~\ref{sec:p4_universal}--\ref{sec:p4_barriers}:
\begin{enumerate}[label=(\arabic*)]
\item \emph{Hoffman's error bound~\cite{Hoffman1952}:} Let $P = \{x \in \R^d : Ax \le b\}$ be a nonempty polyhedron ($A \in \R^{m\times d}$, $b \in \R^m$). There exists a constant $H(A) > 0$, depending only on $A$ (and not on $b$), such that for every $y \in \R^d$, $\operatorname{dist}_2(y, P) \le H(A)\,\|(Ay - b)_+\|_\infty$.
\item \emph{Steiner's formula~\cite{Schneider2014, Gruber2007}:} For any compact convex body $K \subset \R^d$ and any $r \ge 0$, the volume of the outer parallel body $K + r B_2^d$ is a degree-$d$ polynomial in $r$: $\vol_d(K + r B_2^d) = \sum_{j=0}^d r^{d-j}\beta_{d-j} V_j(K)$, where $\beta_m := \vol_m(B_2^m)$ and $V_j(K)$ are the intrinsic volumes ($V_d = \vol_d$, $2V_{d-1} =$ surface area). When $K$ is a polytope, $K + r B_2^d$ decomposes disjointly into normal-cone tubes over the faces $F$ of $K$.
\item \emph{Gautschi's inequality~\cite{Gautschi1959}:} By log-convexity of the Gamma function, for every integer $m \ge 1$ the ball-volume ratio satisfies $\sqrt{\frac{m}{2\pi}} < \frac{\beta_{m-1}}{\beta_m} = \frac{\Gamma(\frac{m}{2}+1)}{\sqrt{\pi}\,\Gamma(\frac{m+1}{2})} < \sqrt{\frac{m+1}{2\pi}}$.
\item \emph{Farkas's lemma~\cite{Farkas1902}:} For $A \in \R^{m\times n}$ and $b \in \R^m$, the linear system $Ax \le b$ is infeasible if and only if there exists $y \in \R_{\ge 0}^m$ with $A^T y = \mathbf{0}$ and $b^T y < 0$.
\item \emph{Venkov--McMullen tiling criterion (for comparison)~\cite{Venkov1954, McMullen1980}:} A compact convex body $K \subset \R^d$ tiles $\R^d$ by translations iff it is a centrally symmetric polytope with centrally symmetric facets and $4$- or $6$-facet belts. Theorem~\ref{thm:p4_general_polytope} concerns the corresponding \emph{congruent} problem, in which arbitrary rotations and aperiodic arrangements are allowed.
\end{enumerate}

\section{Universal Non-Tiling Dihedral-Deficit Theorem}
\label{sec:p4_universal}

We begin with Theorem~\ref{thm:p4_general_polytope} and Corollary~\ref{cor:p4_regular_polytopes}. The proof contains every geometric ingredient of the quantitative simplex bounds in Sections~\ref{sec:p4_d6} and~\ref{sec:p4_d2}: skeleton proximity, normal ridge tubes, Steiner exclusion of the $(d-3)$-skeleton, wedge stripping by spherical caps, and Tonelli averaging. Here they appear without explicit constants, which keeps the structure of the argument visible.

\begin{proof}[Proof of Theorem~\ref{thm:p4_general_polytope}]
Write $K = \bigcap_{m\in\mathcal{F}(K)} H_m$ irredundantly, where $H_m = \{y \in \R^d : n_m\cdot y \le b_m\}$ ($\|n_m\|_2 = 1$) defines the facet $F_m = K \cap \partial H_m$. Set
\[
\delta_{\mathrm{empty}}(K) := \min\Bigl\{\min_{y\in K}\max_{m\in T}(b_m - n_m\cdot y) : T \subseteq \mathcal{F}(K),\; \bigcap_{m\in T} F_m = \emptyset\Bigr\} > 0
\]
(with $\min\emptyset := +\infty$; positivity holds by compactness of $K$ and finiteness of $\mathcal{F}(K)$). For any dihedral angle $\theta \in (0, \pi)$ and $\alpha > 0$, define
\[
E_d(\alpha, \theta) := \frac{1}{2}C_d\alpha + \frac{d\,(\cot\theta)_+}{4\pi}\alpha^2.
\]

\emph{Step 1 (Hoffman skeleton proximity and single-ridge tubes).}
Suppose $r_1 \le \frac{1}{2}\delta_{\mathrm{empty}}(K)$, $x \in \R^d$, $y \in K_j \cap \Int(B_d(x, r_1))$, and let $T \subseteq \mathcal{F}(K)$ be the nonempty set of facets of $K_j$ whose bounding hyperplanes $\partial H_{j,m}$ intersect $\Int(B_d(x, r_1))$. Picking $q_m \in \partial H_{j,m} \cap \Int(B_d(x, r_1))$ for each $m \in T$ gives
\[
b_{j,m} - n_{j,m}\cdot y = \operatorname{dist}(y, \partial H_{j,m}) \le \|y - q_m\|_2 < 2r_1 \le \delta_{\mathrm{empty}}(K),
\]
forcing the face $F_{j,T} := \bigcap_{m\in T} F_{j,m}$ to be nonempty. Across all finitely many facet subsets $T \subseteq \mathcal{F}(K)$ ($|T| \ge 2$) with $F_T \neq \emptyset$ and $\dim(F_T) \le d - 3$ (which covers both non-ridge pairs $|T| = 2$ in non-simple polytopes and all intersections with $|T| \ge 3$), Hoffman's polyhedral error bound~\cite{Hoffman1952} yields a constant $L_{\mathrm{Hoff}}(K) > 0$ depending only on $K$ such that
\[
\operatorname{dist}(y, F_{j,T}) \le L_{\mathrm{Hoff}}(K)\max_{m\in T}\operatorname{dist}(y, \partial H_{j,m}) < 2L_{\mathrm{Hoff}}(K)\,r_1,
\]
and hence $\operatorname{dist}(x, \operatorname{Sk}_{d-3}(K_j)) < C_{\mathrm{prox}}(K)\,r_1$ where $C_{\mathrm{prox}}(K) := 1 + 2L_{\mathrm{Hoff}}(K)$. Consequently, whenever $\operatorname{dist}(x, \operatorname{Sk}_{d-3}(K_j)) \ge C_{\mathrm{prox}}(K)\,r_1$ and $K_j \cap \Int(B_d(x, r_1)) \neq \emptyset$, we must have $\dim(F_{j,T}) \ge d - 2$. Because every $(d-2)$-ridge of a convex $d$-polytope lies in exactly two facets, either $|T| = 1$ (so $K_j \cap B_d(x, r_1)$ is a half-space) or $|T| = 2$ (so $K_j \cap B_d(x, r_1)$ is a $\theta_m$-wedge with $\theta_m \in \Theta_K$).

Fix the ridge $R = F_a \cap F_b$ of $K$ (with centroid $c_R$ and $(d-2)$-subspace $L_R := \operatorname{span}(R - c_R)$) and define the shrunk ridge $R' := \frac{1}{2}R + \frac{1}{2}c_R$, which stays at positive distance $\delta_R > 0$ from every facet hyperplane $\partial H_k$ ($k \notin \{a, b\}$) of $K$. For any $\tau \in (0, \delta_R)$, the normal $\theta_R$-wedge tube
\[
W_{j,R}(\tau) := \bigl\{x + w : x \in R'_j,\; w \in L_{R_j}^\perp,\; \|w\|_2 < \tau,\; n_{j,a}\cdot w < 0,\; n_{j,b}\cdot w < 0\bigr\}
\]
lies strictly inside $\Int(K_j)$---hence $\{W_{j,R}(\tau)\}_{j\in I}$ are pairwise disjoint across the packing $\mathcal{P}$---with volume $\vol_d(W_{j,R}(\tau)) = \frac{\theta_R}{2}\tau^2\vol_{d-2}(R')$. By Steiner's formula applied to the finitely many faces of $\operatorname{Sk}_{d-3}(K)$ (each of dimension at most $d - 3$), $\vol_d(\operatorname{Sk}_{d-3}(K) + B_d(\mathbf{0}, \rho)) = \mathcal{O}_K(\rho^3)$ as $\rho \to 0^+$. Choose $r_1 > 0$ sufficiently small that
\[
r_1 < \frac{1}{2}\min\bigl(\delta_{\mathrm{empty}}(K),\, \delta_R\bigr),
\qquad
\tau := 2C_{\mathrm{prox}}(K)\,r_1 < \delta_R,
\qquad
\rho := 3C_{\mathrm{prox}}(K)\,r_1,
\]
and $\vol_d(\operatorname{Sk}_{d-3}(K) + B_d(\mathbf{0}, \rho)) \le \frac{1}{2}\vol_d(W_R(\tau))$.

Fix a large box $[-L, L]^d$, set $E_L := [-L, L]^d \setminus \bigcup_{j\in I} K_j$, let $I_{\mathrm{core}}(L)$ index copies $K_j \subseteq [-(L - \operatorname{diam}(K) - 1), L - \operatorname{diam}(K) - 1]^d$, and let $I_{\mathrm{in}}(L)$ index copies meeting $[-L, L]^d$. For each $j \in I_{\mathrm{core}}(L)$, define the good and bad subsets of $R'_j$:
\[
G_{j,R} := \bigl\{x \in R'_j : \operatorname{dist}(x, \operatorname{Sk}_{d-3}(K_\ell)) \ge C_{\mathrm{prox}}(K)\,r_1\ \forall\,\ell \neq j\bigr\},
\qquad
B_{j,R} := R'_j \setminus G_{j,R}.
\]
Every point $x + w$ with $x \in B_{j,R}$ and $w \in L_{R_j}^\perp$, $\|w\|_2 < \tau$, lies at distance less than $C_{\mathrm{prox}}(K)\,r_1 + \tau = \rho$ from $\operatorname{Sk}_{d-3}(K_\ell)$ for some $\ell \in I_{\mathrm{in}}(L)$. Because the tubes $\{W_{j,R}(\tau)\}_{j \in I_{\mathrm{core}}(L)}$ are pairwise disjoint,
\begin{align*}
\frac{\theta_R}{2}\tau^2 \sum_{j\in I_{\mathrm{core}}(L)} \vol_{d-2}(B_{j,R})
&\le |I_{\mathrm{in}}(L)|\,\vol_d\bigl(\operatorname{Sk}_{d-3}(K) + B_d(\mathbf{0}, \rho)\bigr) \\
&\le \frac{1}{2}\frac{\theta_R}{2}\tau^2 |I_{\mathrm{core}}(L)|\vol_{d-2}(R') + \mathcal{O}_K(L^{d-1}),
\end{align*}
yielding the surviving good-ridge measure bound
\begin{equation}
\sum_{j\in I_{\mathrm{core}}(L)} \vol_{d-2}(G_{j,R})
\ge \frac{1}{2}|I_{\mathrm{core}}(L)|\vol_{d-2}(R') - \mathcal{O}_K(L^{d-1}).
\label{eq:p4_univ_good}
\end{equation}

\emph{Step 2 (All-angle wedge bounds and finite lexicographic state-tree termination).}
Let $W = \{n_1\cdot y \le s_1,\; n_2\cdot y \le s_2\}$ ($n_1\cdot n_2 = -\cos\theta_m$, $\mathbf{0} \notin \Int(W)$) be a closed $\theta_m$-wedge, and let $W_0 := \{n_1\cdot y \le 0,\; n_2\cdot y \le 0\}$. For any $r > 0$ and $\alpha, \gamma > 0$:
\begin{itemize}
\item \emph{Upper bound under small positive shift:} Set $s_+(W) := \max(s_1, s_2, 0)$. If $s_+(W) \le \alpha r$, assume without loss of generality $s_1 \le 0$ and $s_2 \le \alpha r$. In orthonormal coordinates $(u_1, u_2, u')$ with $n_2 = e_1$ and $n_1 = -(\cos\theta_m)e_1 + (\sin\theta_m)e_2$, points in $(W \setminus W_0) \cap B_d(\mathbf{0}, r)$ satisfy $0 < u_1 \le \alpha r$ and $u_2 \le u_1\cot\theta_m \le u_1(\cot\theta_m)_+$. Splitting each slice $\{u_1 = t\}$ into $\{u_2 \le 0\}$ (half the slice, area $\le \frac{1}{2}\beta_{d-1}r^{d-1}$) and $\{0 < u_2 \le t(\cot\theta_m)_+\}$ (area $\le \beta_{d-2}r^{d-2}t(\cot\theta_m)_+$) and integrating over $t \in (0, \alpha r]$ yields
\[
\phi(W, r) \le \frac{\theta_m}{2\pi} + E_d(\alpha, \theta_m) \le \frac{\theta_m}{2\pi} + E_d(\alpha, \theta_{\min}).
\]
\item \emph{Stripping dichotomy:} If $s_+(W) > \alpha r > 0$, then $\mathbf{0} \notin \Int(W)$ forces $\min(s_1, s_2) \le 0$, so one half-space avoids $\mathbf{0}$ and the bounding hyperplane of the other misses $B_d(\mathbf{0}, \alpha r)$.
\item \emph{Unconditional lower bound:} If $W$ meets $B_d(\mathbf{0}, \gamma r)$ at $q$, then $q + W_0 \subseteq W$ and $W_0 \setminus W \subseteq \bigcup_{k=1}^2 \{n_k\cdot q < n_k\cdot y \le 0\}$ give $\phi(W, r) \ge \frac{\theta_m}{2\pi} - 2C_d\gamma$ for every $\theta_m \in (0, \pi)$ (and similarly any half-space $H$ meeting $B_d(\mathbf{0}, \gamma r)$ satisfies $\phi(H, r) \ge \frac{1}{2} - C_d\gamma$).
\end{itemize}

Now fix $x \in G_{i,R}$ and set $N_{\max} := \lfloor 4\pi/\theta_{\min}\rfloor$. Define the positive over-packing gap
\[
\Delta_{\mathrm{gap}} := \min\left\{\frac{\theta_R}{2\pi} + \frac{a}{2} + \sum_{m=1}^M b_m\frac{\theta_m}{2\pi} - 1 > 0 \;:\; a, b_m \in \Z_{\ge 0},\; 0 \le a + \sum_{m=1}^M b_m \le N_{\max}\right\} > 0,
\]
and put $\beta_1 := \min\bigl(\frac{1}{4},\; \frac{\theta_{\min}}{8\pi C_d}\bigr)$ and $r_2 := \beta_1 r_1$. Inside $B_d(x, r_1)$, $K_i$ is a centered $\theta_R$-wedge and every neighbor $K_j$ ($j \neq i$) meeting $B_d(x, r_2)$ is a half-space or $\theta_m$-wedge satisfying $\phi_x(K_j, r_1) \ge \frac{\theta_{\min}}{2\pi} - 2C_d\beta_1 \ge \frac{\theta_{\min}}{4\pi}$. Disjointness caps the number of active neighbors meeting $B_d(x, r_2)$ by $N_{\max}$.

Set $\eta_{\mathrm{dust}} := \frac{\min(\Delta_{\mathrm{loc}}(K; R),\; \Delta_{\mathrm{gap}})}{4 N_{\max}}$, choose $t_* \in (0, 1)$ with $f_d(t_*) \le \eta_{\mathrm{dust}}$ via \eqref{eq:p4_cap}, choose $\alpha \in (0, \frac{1}{2}t_*]$ so that $N_{\max}E_d(\alpha, \theta_{\min}) \le \frac{1}{4}\Delta_{\mathrm{loc}}(K; R)$, and set $\beta_{\mathrm{prune}} := \min\bigl(\frac{t_*}{2},\; \frac{\Delta_{\mathrm{gap}}}{4 N_{\max} C_d}\bigr)$.

Starting at $r = r_2$, maintain a classification of the $\le N_{\max}$ neighbors into: (i) $h$ active \emph{quasi-half-spaces} (either a half-space or a stripped wedge $H_1 \cap H_2$ with $\operatorname{dist}(x, \partial H_2) \ge t_* r$, obeying $\phi \le \frac{1}{2}$ and $\phi \ge \frac{1}{2} - C_d\gamma_j - \eta_{\mathrm{dust}}$ when meeting $B_d(x, \gamma_j r)$), (ii) $b_m$ active $\theta_m$-wedges ($1 \le m \le M$), and (iii) \emph{dust} neighbors at distance $\ge t_* r$ from $x$ (each obeying $\phi \le f_d(t_*) \le \eta_{\mathrm{dust}}$). By monotonicity of $f_d$, all statuses persist as $r$ decreases. Track the lexicographic potential $\Psi := \bigl(h + \sum_{m=1}^M b_m,\; \sum_{m=1}^M b_m\bigr) \in \{0, \dots, N_{\max}\}^2$:
\begin{enumerate}[label=(\arabic*)]
\item \emph{Over-packed state:} If $\frac{\theta_R}{2\pi} + \frac{h}{2} + \sum_{m=1}^M b_m\frac{\theta_m}{2\pi} > 1$, then by definition of $\Delta_{\mathrm{gap}}$ this sum is at least $1 + \Delta_{\mathrm{gap}}$. Summing lower bounds over $K_i$ and the active neighbors (letting $\gamma_j := \operatorname{dist}(x, K_j)/r$) yields
\[
1 + \Delta_{\mathrm{gap}} - 2C_d\sum_j \gamma_j - N_{\max}\eta_{\mathrm{dust}} \le 1,
\]
so $\sum_j \gamma_j \ge \frac{3\Delta_{\mathrm{gap}}}{8C_d}$ and hence some active neighbor obeys $\gamma_j > \beta_{\mathrm{prune}}$. Contracting $r \leftarrow \frac{\beta_{\mathrm{prune}}}{t_*}r \le \frac{1}{2}r$ pushes that neighbor into dust ($\operatorname{dist}(x, K_j) > t_* r_{\mathrm{new}}$), strictly decreasing $h + \sum b_m$.
\item \emph{Under-packed state with large positive shift:} Otherwise, by definition of $\Delta_{\mathrm{loc}}(K; R)$, $\frac{\theta_R}{2\pi} + \frac{h}{2} + \sum_{m=1}^M b_m\frac{\theta_m}{2\pi} \le 1 - \Delta_{\mathrm{loc}}(K; R)$. If any active wedge has $s_+ > \alpha r$, contracting $r \leftarrow \frac{\alpha}{t_*}r \le \frac{1}{2}r$ strips that wedge into a quasi-half-space (or dust), strictly decreasing $\sum b_m$ without increasing $h + \sum b_m$.
\item \emph{Terminal stop:} If neither (1) nor (2) holds, every active wedge obeys $s_+ \le \alpha r$, so the occupied volume fraction is at most $(1 - \Delta_{\mathrm{loc}}(K; R)) + N_{\max}E_d(\alpha, \theta_{\min}) + N_{\max}\eta_{\mathrm{dust}} \le 1 - \frac{1}{2}\Delta_{\mathrm{loc}}(K; R)$, leaving $\phi_x(E_L, r) \ge \frac{1}{2}\Delta_{\mathrm{loc}}(K; R)$.
\end{enumerate}
Because $\Psi$ decreases strictly at every non-terminal step from at most $(N_{\max}, N_{\max})$, the procedure terminates in at most $(N_{\max} + 1)^2$ steps across a finite list of deterministic radius--deficit pairs $\{(v_t, \epsilon_t)\}_{t=1}^T$ with $v_t \in (0, r_2]$ and $\epsilon_t \ge \frac{1}{2}\Delta_{\mathrm{loc}}(K; R)$.

\emph{Step 3 (Tonelli averaging).}
For each $t \in \{1, \dots, T\}$, the set $F_{j,R,t} := \{x \in G_{j,R} : \vol_d(E_L \cap B_d(x, v_t)) \ge \epsilon_t\beta_d v_t^d\}$ is closed in $G_{j,R}$; setting $\widetilde{G}_{j,R,t} := F_{j,R,t} \setminus \bigcup_{s < t} F_{j,R,s}$ partitions $G_{j,R}$ into Borel sets. Put $A_t := \sum_{j\in I_{\mathrm{core}}(L)}\mathcal{H}^{d-2}(\widetilde{G}_{j,R,t})$. By Tonelli's theorem,
\[
\epsilon_t A_t
\le \frac{1}{\beta_d v_t^d}\int_{E_L}\sum_{j\in I_{\mathrm{core}}(L)}\mathcal{H}^{d-2}\bigl(\widetilde{G}_{j,R,t}\cap B_d(p, v_t)\bigr)\,dp.
\]
For any $p \in E_L$ and any copy $K_j$ with some $x_j \in \widetilde{G}_{j,R,t}\cap B_d(p, v_t)$, we have $B_d(p, r_1) \subset B_d(x_j, r_1 + v_t) \subset B_d(x_j, \delta_R)$ (since $v_t \le r_2 \le \frac{1}{4}r_1$ and $r_1 < \frac{1}{2}\delta_R$). Hence $K_j \cap B_d(p, r_1)$ is a $\theta_R$-wedge meeting $B_d(p, v_t)$, which obeys $\phi_p(K_j, r_1) \ge \frac{\theta_R}{2\pi} - 2C_d\frac{v_t}{r_1} \ge \frac{\theta_R}{4\pi}$ (by choice of $\beta_1$). Disjointness of $\{K_j\}$ caps the number of contributing indices $j$ at $m_t \le \lfloor 4\pi/\theta_R\rfloor$, and each flat $(d-2)$-slice has $\mathcal{H}^{d-2}(R'_j \cap B_d(p, v_t)) \le \beta_{d-2}v_t^{d-2}$. Using $\beta_{d-2}/\beta_d = d/(2\pi)$ gives
\[
\epsilon_t A_t \le \frac{d\,\lfloor 4\pi/\theta_R\rfloor}{2\pi v_t^2}\vol_d(E_L).
\]
Dividing by $\epsilon_t$, summing over $t = 1, \dots, T$, applying \eqref{eq:p4_univ_good}, and letting $L \to \infty$ gives $\vol_d(E_L) \ge \kappa(K)|I_{\mathrm{core}}(L)|\vol_d(K) - \mathcal{O}_K(L^{d-1})$ and hence $\bar{\delta}(\mathcal{P}) \le (1 + \kappa(K))^{-1}$ with
\[
\kappa(K) := \frac{\pi\vol_{d-2}(R')}{d\vol_d(K)\,\lfloor 4\pi/\theta_R\rfloor\sum_{t=1}^T(\epsilon_t v_t^2)^{-1}} > 0. \qedhere
\]
\end{proof}

\begin{proof}[Proof of Corollary~\ref{cor:p4_regular_polytopes}]
By the classification of regular convex polytopes in dimension $d \ge 3$~\cite{Coxeter1973}, every regular convex $d$-polytope is one of the regular simplices $\Delta^d$, cubes $Q^d$, cross-polytopes $B_1^d$, the $3$D dodecahedron and icosahedron, or the $4$D $24$-cell, $120$-cell, and $600$-cell. For regular simplices $\Delta^d$ ($d \ge 3$), $\theta_d/\pi = \frac{1}{\pi}\arccos(1/d) \notin \Q$ (by Niven's theorem~\cite{Niven1956} for $d \ge 3$), so no integer combination $\frac{a}{2} + (b+1)\frac{\theta_d}{2\pi}$ equals $1$. For regular cross-polytopes $B_1^d$ ($d \ge 5$), $\theta = \arccos(\frac{2}{d} - 1)$ obeys $\frac{2}{3} < \theta/\pi < 1$, and $\Delta_{\mathrm{loc}} = 0$ would require $a, b \in \Z_{\ge 0}$ solving $a\pi + (b + 1)\theta = 2\pi$: for $b = 0$, the remaining angle $2\pi - \theta \in (\pi, \frac{4\pi}{3})$ is not an integer multiple of $\pi$; for $b = 1$, $2\pi - 2\theta \in (0, \frac{2\pi}{3})$ is not an integer multiple of $\pi$; and for $b \ge 2$, $(b + 1)\theta \ge 3\theta > 2\pi$. Direct numerical evaluation yields the listed gaps for $B_1^3$ ($\theta = \arccos(-1/3)$, $1 - \frac{3\theta}{2\pi} \approx 0.08774$), the dodecahedron ($\theta = \arccos(-1/\sqrt{5})$, $1 - \frac{3\theta}{2\pi} \approx 0.02862$), the icosahedron ($\theta = \arccos(-\sqrt{5}/3)$, $\frac{1}{2} - \frac{\theta}{2\pi} \approx 0.11614$), the $120$-cell ($\theta = \frac{4\pi}{5}$, $\frac{1}{2} - \frac{2}{5} = \frac{1}{10}$), and the $600$-cell ($\theta = \arccos(-\frac{1+3\sqrt{5}}{8})$, $\frac{1}{2} - \frac{\theta}{2\pi} \approx 0.04312$). Conversely, $Q^d$ ($4\cdot\frac{\pi}{2} = 2\pi$), $B_1^4$ ($3\cdot\frac{2\pi}{3} = 2\pi$), and the $24$-cell ($3\cdot\frac{2\pi}{3} = 2\pi$) all satisfy $\Delta_{\mathrm{loc}} = 0$ and tile $\R^d$. The multi-shape extension follows verbatim by applying Steps~1--3 to the ridge $R$ of $K^{(1)}$ with $\Theta_{\mathcal{K}}$ replacing $\Theta_K$.
\end{proof}

\section{Quantitative Simplex Framework and Baseline \texorpdfstring{$d^{-6}$}{d\^{}\{-6\}} Descent}
\label{sec:p4_d6}

We now specialize to regular $d$-simplices $\Delta^d$ with $d \ge 4$ and sharpen each step of Section~\ref{sec:p4_universal} so that no exponential dependence on $d$ remains. The resulting baseline bound (Proposition~\ref{prop:p4_d6}) serves two purposes. It provides the quantitative framework for Section~\ref{sec:p4_d2}, and it proves Theorem~\ref{thm:p4_main_d2} directly for $4 \le d \le 99$.

\begin{lemma}[Barycentric skeleton proximity]
\label{lem:p4_prox}
Let $d \ge 4$, $r_1 \in (0, h_d/12]$, $x \in \R^d$, and let $\Delta_j$ be a unit-edge regular $d$-simplex meeting $\Int(B_d(x, r_1))$. If at least three distinct facet hyperplanes $\partial H_{j,m}$ ($m \in T$, $|T| = 3$) intersect $\Int(B_d(x, r_1))$, then $\operatorname{dist}(x, \operatorname{Sk}_{d-3}(\Delta_j)) < C_{\mathrm{prox}}(d)\,r_1$, where $S_{\max}(d) := 3 + \sqrt{3(1 - 2/d)}$ and
\[
C_{\mathrm{prox}}(d) := 1 + \frac{1}{h_d}\sqrt{\frac{8 + (S_{\max}(d) - 4)^2 + S_{\max}(d)^2}{2}} < 6.562 < 6.6
\]
for all $d \ge 4$ ($C_{\mathrm{prox}}(4) < 5.5519$).
\end{lemma}

\begin{proof}
Pick $y \in \Delta_j \cap \Int(B_d(x, r_1))$ and $q_m \in \partial H_{j,m} \cap \Int(B_d(x, r_1))$ for each $m \in T$. Since $h_d\lambda_m(y) = \operatorname{dist}(y, \partial H_{j,m}) = -n_{j,m}\cdot(y - q_m) \le \|y - q_m\|_2 < 2r_1$, the scaled coordinates $a_m := \frac{h_d}{r_1}\lambda_m(y)$ lie in $[0, 2)$. Writing $y - q_m = (y - x) + (x - q_m)$ and summing over $m \in T$ gives
\begin{align*}
\sum_{m\in T} a_m
&= \frac{1}{r_1}\left(-\Bigl(\sum_{m\in T} n_{j,m}\Bigr)\cdot(y - x) - \sum_{m\in T} n_{j,m}\cdot(x - q_m)\right) \\
&< \Bigl\|\sum_{m\in T} n_{j,m}\Bigr\|_2 + 3
= \sqrt{3(1 - 2/d)} + 3 = S_{\max}(d),
\end{align*}
using $n_{j,a}\cdot n_{j,b} = -1/d$ ($a \neq b$). Because $S_{\max}(d) < 3 + \sqrt{3} < 4.74$ and $r_1 \le h_d/12$, the remaining barycentric sum obeys $S := \sum_{m\notin T}\lambda_m(y) = 1 - \frac{r_1}{h_d}\sum_{m\in T} a_m > 1 - \frac{4.74}{12} = 0.605 > 0$.

Define $z \in F_{j,T} \subset \operatorname{Sk}_{d-3}(\Delta_j)$ by setting its barycentric coordinates to $\mu_m := 0$ ($m \in T$) and $\mu_m := \lambda_m(y)/S$ ($m \notin T$). Because all edges of $\Delta_j$ have unit length, the Euclidean squared distance between two points with barycentric coordinates $\mu, \lambda$ is $\|z - y\|_2^2 = \frac{1}{2}\sum_{m=0}^d (\mu_m - \lambda_m)^2$. Using $\sum_{m\notin T}\lambda_m(y)^2 \le (\sum_{m\notin T}\lambda_m(y))^2 = S^2$ and $1 - S = \sum_{m\in T}\lambda_m(y)$ yields
\[
\|z - y\|_2^2
= \frac{1}{2}\left[\sum_{m\in T}\lambda_m(y)^2 + \left(\frac{1 - S}{S}\right)^2\sum_{m\notin T}\lambda_m(y)^2\right]
\le \frac{r_1^2}{2h_d^2}\left[\sum_{m\in T} a_m^2 + \left(\sum_{m\in T} a_m\right)^2\right].
\]
For $a_1, a_2, a_3 \in [0, 2]$ with $s := a_1 + a_2 + a_3 \le S_{\max}(d)$, we claim $\sum_{i=1}^3 a_i^2 \le 8 + (S_{\max}(d) - 4)^2$. Indeed, if $s \le 4$ then $\sum a_i^2 \le 2\sum a_i \le 8$; if $s \in (4, S_{\max}(d)]$, write $b_i := 2 - a_i \ge 0$ (so $\sum b_i = 6 - s \in [6 - S_{\max}(d), 2)$), whence
\[
\sum_{i=1}^3 a_i^2 = 12 - 4(6 - s) + \sum_{i=1}^3 b_i^2
\le 4s - 12 + (6 - s)^2 = 8 + (s - 4)^2 \le 8 + (S_{\max}(d) - 4)^2.
\]
Finally, $\operatorname{dist}(x, \operatorname{Sk}_{d-3}(\Delta_j)) \le \|x - y\|_2 + \|y - z\|_2 < C_{\mathrm{prox}}(d)\,r_1$. Since $S_{\max}(d)$ increases and $h_d$ decreases with $d$, $C_{\mathrm{prox}}(d)$ increases monotonically toward $1 + \sqrt{8 + (\sqrt{3}-1)^2 + (3+\sqrt{3})^2} < 6.562$.
\end{proof}

\begin{lemma}[All-ridge disjoint tubes and Steiner exclusion]
\label{lem:p4_tubes}
Let $d \ge 4$, $\eta \in (0, 1)$, and $0 < \tau \le \frac{\eta h_d}{2(d-1)}$. For each simplex $\Delta_i$ and each of its $\binom{d+1}{2}$ ridges $R = F_{\{a,b\}}$ (centroid $c_R$, subspace $L_R := \operatorname{span}(R - c_R)$), define $R'_\eta := (1 - \eta)R + \eta c_R$ and
\[
W_{i,R}(\tau) := \bigl\{x + w : x \in R'_\eta,\; w \in L_R^\perp,\; \|w\|_2 < \tau,\; n_{i,a}\cdot w < 0,\; n_{i,b}\cdot w < 0\bigr\}.
\]
\begin{enumerate}[label=(\roman*)]
\item The $\binom{d+1}{2}$ tubes $\{W_{i,R}(\tau)\}_R$ are pairwise disjoint inside $\Int(\Delta_i)$, with total volume ratio
\[
V_{\mathrm{good}}(d, \eta, \tau)
:= \frac{\sum_R \vol_d(W_{i,R}(\tau))}{\vol_d(\Delta^d)}
= \frac{\theta_d}{2}\tau^2(1 - \eta)^{d-2}\,d^2(d - 1)\sqrt{d^2 - 1}.
\]
\item Every $x \in R'_\eta$ obeys $\operatorname{dist}(x, \partial H_{i,k}) \ge \frac{\eta h_d}{d-1}$ for all $k \notin \{a, b\}$. Hence for $r_1 < \frac{\eta h_d}{2(d-1)}$, $\Delta_i \cap B_d(x, r_1)$ is a centered $\theta_d$-wedge and distinct shrunk ridges of $\Delta_i$ are separated by at least $\frac{\eta h_d}{d-1} > 2r_1$.
\item With $m := d - 3$, for every $\rho > 0$,
\begin{align*}
V_{\mathrm{bad}}(\rho)
&:= \frac{\vol_d(\operatorname{Sk}_{d-3}(\Delta^d) + B_d(\mathbf{0}, \rho))}{\vol_d(\Delta^d)} \\
&\le \binom{d+1}{3}\beta_3\rho^3\frac{\vol_m(\Delta^m)}{\vol_d(\Delta^d)}\!\left(1 + \frac{\pi}{5}\bigl(e^{\sqrt{2}\,m(m+1)\rho} - 1\bigr)\right).
\end{align*}
\end{enumerate}
\end{lemma}

\begin{figure}[htbp]
\centering
\includegraphics[width=0.80\linewidth]{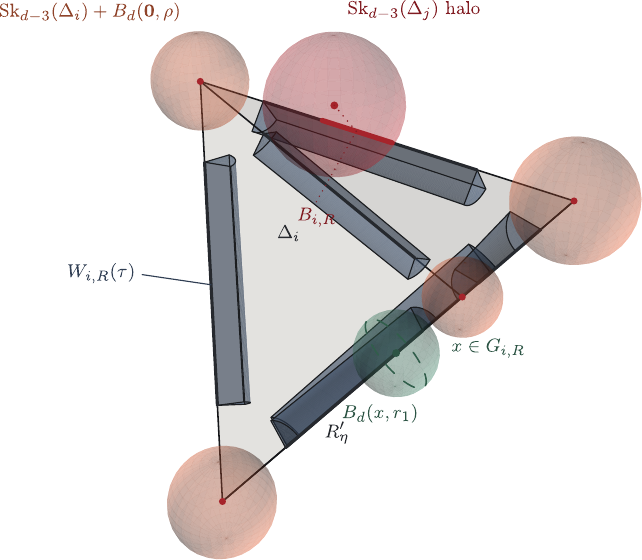}
\caption{Ridge-tube and Steiner-exclusion geometry for $\Delta_i$ in $d = 3$ (Lemmas~\ref{lem:p4_prox}--\ref{lem:p4_tubes} and Proposition~\ref{prop:p4_d6}): the $6$ pairwise-disjoint normal $\theta_3$-wedge tubes $W_{i,R}(\tau)$ around shrunk ridges $R'_\eta$, $(d-3)$-skeleton vertex halos $\operatorname{Sk}_{d-3}(\Delta_i) + B_d(\mathbf{0}, \rho)$, a good-ridge probe ball $B_d(x, r_1)$ ($x \in G_{i,R}$), and an external neighbor halo from $\operatorname{Sk}_{d-3}(\Delta_j)$ intercepting the bad segment $B_{i,R}$.}
\label{fig:p4_ridge_tubes}
\end{figure}

\begin{proof}
Every vertex of $R = F_{\{a,b\}}$ has barycentric coordinates summing to $1$ on the $d - 1$ indices $k \notin \{a, b\}$, so $c_R$ has $\lambda_k(c_R) = \frac{1}{d-1}$ for all $k \notin \{a, b\}$. Thus every $x \in R'_\eta = (1-\eta)R + \eta c_R$ satisfies $\lambda_k(x) \ge \frac{\eta}{d-1}$ and hence $\operatorname{dist}(x, \partial H_{i,k}) = h_d\lambda_k(x) \ge \frac{\eta h_d}{d-1}$ for all $k \notin \{a, b\}$, proving (ii) and ensuring $W_{i,R}(\tau) \subset \Int(\Delta_i)$. Moreover, for two distinct ridges $R_1 = F_{\{a_1,b_1\}}$ and $R_2 = F_{\{a_2,b_2\}}$, pick $k \in \{a_2, b_2\} \setminus \{a_1, b_1\}$: every $y_1 \in W_{i,R_1}(\tau)$ obeys $\operatorname{dist}(y_1, \partial H_{i,k}) > \frac{\eta h_d}{d-1} - \tau \ge \frac{\eta h_d}{2(d-1)} \ge \tau$, whereas every $y_2 \in W_{i,R_2}(\tau)$ lies within $\tau$ of $R_2 \subset \partial H_{i,k}$, proving pairwise disjointness. Multiplying $\vol_d(W_{i,R}(\tau)) = \frac{\theta_d}{2}\tau^2(1-\eta)^{d-2}\vol_{d-2}(\Delta^{d-2})$ by $\binom{d+1}{2}$ and simplifying
\[
\binom{d+1}{2}\frac{\vol_{d-2}(\Delta^{d-2})}{\vol_d(\Delta^d)}
= \frac{(d+1)d}{2}\cdot\frac{\sqrt{d-1}/((d-2)!\,2^{(d-2)/2})}{\sqrt{d+1}/(d!\,2^{d/2})}
= d^2(d - 1)\sqrt{d^2 - 1}
\]
proves (i).

For (iii), $\operatorname{Sk}_{d-3}(\Delta^d)$ is the union of $\binom{d+1}{3}$ congruent $m$-simplices $\Delta^m$ ($m = d - 3$). By Steiner's formula on a single $m$-simplex embedded in $\R^d$,
\[
\vol_d(\Delta^m + B_d(\mathbf{0}, \rho))
= \beta_3\rho^3\vol_m(\Delta^m) + \sum_{k=1}^m \binom{m+1}{k}\gamma_{m,k}\,\beta_{k+3}\rho^{k+3}\vol_{m-k}(\Delta^{m-k}),
\]
where $\gamma_{m,k}$ is the normalized external solid angle of a $(m-k)$-face of $\Delta^m$ inside $\aff(\Delta^m)$. Every proper face $F \subsetneq \Delta^m$ has normal cone contained in a closed half-space, so $\gamma_{m,k} \le \frac{1}{2}$. Furthermore, $\beta_n$ achieves its global maximum at $n = 5$, so $\beta_{k+3}/\beta_3 \le \beta_5/\beta_3 = 2\pi/5$ for all $k \ge 1$; we also have $\binom{m+1}{k} \le (m+1)^k/k!$ and
\[
\frac{\vol_{m-k}(\Delta^{m-k})}{\vol_m(\Delta^m)}
= \frac{m!}{(m-k)!}\,2^{k/2}\sqrt{\frac{m - k + 1}{m + 1}}
\le (\sqrt{2}\,m)^k.
\]
Summing $\frac{1}{2}\cdot\frac{2\pi}{5}\sum_{k=1}^m \frac{(\sqrt{2}\,m(m+1)\rho)^k}{k!} \le \frac{\pi}{5}(e^{\sqrt{2}\,m(m+1)\rho} - 1)$ and taking the union bound over all $\binom{d+1}{3}$ faces yields (iii) (Figure~\ref{fig:p4_ridge_tubes}).
\end{proof}

\begin{figure}[htbp]
\centering
\includegraphics[width=0.78\linewidth]{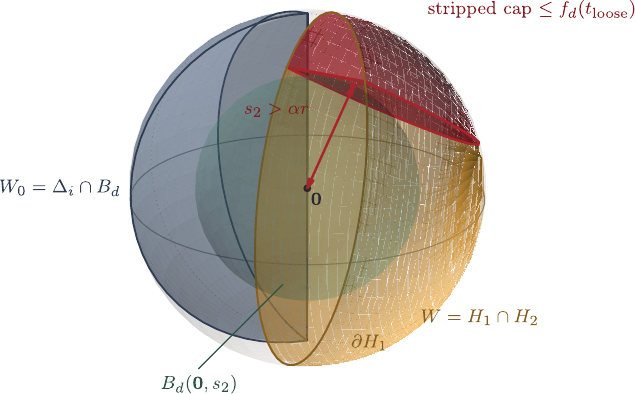}
\caption{Positive-shift dichotomy and spherical-cap stripping (Lemma~\ref{lem:p4_slab}(iv) and Proposition~\ref{prop:p4_descent}) inside $B_d(\mathbf{0}, r)$: the centered reference wedge $W_0 = \Delta_i \cap B_d(\mathbf{0}, r)$ faces a shifted neighbor wedge $W = H_1 \cap H_2$ with $s_+(W) = s_2 > \alpha r$. Because $\partial H_2$ avoids $B_d(\mathbf{0}, s_2)$, stripping $H_2$ replaces $W$ by $H_1$ at the cost of the spherical cap $H_1 \cap H_2^c \cap B_d(\mathbf{0}, r)$ of normalized measure $\le f_d(t_{\mathrm{loose}})$ upon contracting $r \leftarrow \frac{\alpha}{t_{\mathrm{loose}}}r$.}
\label{fig:p4_dichotomy}
\end{figure}

\begin{lemma}[Sharpened half-slab bounds and positive-shift dichotomy]
\label{lem:p4_slab}
Let $d \ge 4$, $r > 0$, and let $K \subset \R^d$ be closed and convex with $\mathbf{0} \notin \Int(K)$.
\begin{enumerate}[label=(\roman*)]
\item $\phi(K, r) \le \frac{1}{2}$; if $H = \{n\cdot y \le s\}$ ($s \le 0$, $\|n\|_2 = 1$) meets $B_d(\mathbf{0}, \gamma r)$, then $\phi(H, r) \ge \frac{1}{2} - C_d\gamma$.
\item If a closed $\theta_d$-wedge $W = \{n_1\cdot y \le s_1,\; n_2\cdot y \le s_2\}$ ($n_1\cdot n_2 = -1/d$, $\mathbf{0} \notin \Int(W)$) meets $B_d(\mathbf{0}, \gamma r)$, then $\phi(W, r) \ge w_d - s_{\mathrm{half}}(d)C_d\gamma$.
\item Setting $s_+(W) := \max(s_1, s_2, 0) \ge 0$: if $s_+(W) \le \alpha r$ ($\alpha > 0$), then $\phi(W, r) \le w_d + E_d(\alpha)$, where $E_d(\alpha) := \frac{1}{2}C_d\alpha + \frac{d}{4\pi\sqrt{d^2-1}}\alpha^2$.
\item If $s_+(W) > \alpha r > 0$, then one facet shift exceeds $\alpha r$ (say $s_2 > \alpha r$) and the other obeys $s_1 \le 0$; hence $W = H_1 \cap H_2$ satisfies $\mathbf{0} \notin \Int(H_1)$ and $\mathbf{0} \in \Int(H_2)$ with $\operatorname{dist}(\mathbf{0}, \partial H_2) = s_2 > \alpha r$ (Figure~\ref{fig:p4_dichotomy}).
\end{enumerate}
\end{lemma}

\begin{proof}
Part (i) follows immediately from hyperplane separation (giving $K$ inside a half-space through $\mathbf{0}$) and integrating slice volumes $\le \beta_{d-1}r^{d-1}$ across the slab $\{s < n\cdot y \le 0\}$ of width $|s| \le \gamma r$.

For (ii), pick $q \in W \cap B_d(\mathbf{0}, \gamma r)$ and set $W_0 := \{n_1\cdot y \le 0,\; n_2\cdot y \le 0\}$. Since $n_k\cdot q \le s_k$ ($k = 1, 2$), we have $W_0 \setminus W \subseteq S_1 \cup S_2$, where $S_2 := \{n_2\cdot q < n_2\cdot y \le 0,\; n_1\cdot y \le 0\}$ and $S_1$ is symmetric. In orthonormal coordinates $(u_1, u_2, u')$ with $n_2 = e_1$ and $n_1 = -\frac{1}{d}e_1 + \frac{\sqrt{d^2-1}}{d}e_2$, any point in $S_2$ satisfies $u_1 \le 0$ and $-\frac{1}{d}u_1 + \frac{\sqrt{d^2-1}}{d}u_2 \le 0$, hence $u_2 \le u_1/\sqrt{d^2-1} \le 0$. Thus $S_2$ occupies at most half of every hyperplane slice $\{u_1 = t\}$ inside $B_d(\mathbf{0}, r)$, giving $\vol_d(S_2 \cap B_d(\mathbf{0}, r)) \le \frac{1}{2}\beta_{d-1}r^{d-1}(-n_2\cdot q)_+$. Summing over $S_1, S_2$ and noting that
\[
(-n_1\cdot q)_+ + (-n_2\cdot q)_+
\le \max\bigl(\|n_1\|_2,\, \|n_2\|_2,\, \|n_1 + n_2\|_2\bigr)\|q\|_2
= \sqrt{2(1 - 1/d)}\,\|q\|_2
\]
(as $\|n_1 + n_2\|_2 = \sqrt{2(1 - 1/d)} > 1$ for $d \ge 4$) yields $\phi(W_0 \setminus W, r) \le \frac{1}{2}\sqrt{2(1-1/d)}C_d\gamma = s_{\mathrm{half}}(d)C_d\gamma$, proving (ii).

For (iii), assume $s_1 \le 0$ and $s_2 \le \alpha r$. In the same coordinates $(u_1, u_2, u')$, each point of $(W \setminus W_0) \cap B_d(\mathbf{0}, r)$ satisfies $0 < u_1 \le \alpha r$ and $u_2 \le u_1/\sqrt{d^2-1}$. Splitting each slice $\{u_1 = t\}$ into $\{u_2 \le 0\}$ (area $\le \frac{1}{2}\beta_{d-1}r^{d-1}$) and $\{0 < u_2 \le t/\sqrt{d^2-1}\}$ (area $\le \beta_{d-2}r^{d-2}t/\sqrt{d^2-1}$) and integrating over $t \in (0, \alpha r]$ yields $\phi(W \setminus W_0, r) \le \frac{1}{2}C_d\alpha + \frac{\beta_{d-2}}{2\beta_d\sqrt{d^2-1}}\alpha^2 = E_d(\alpha)$. Part (iv) is immediate from $\min(s_1, s_2) \le 0 < \alpha r < s_+(W)$.
\end{proof}

\begin{proposition}[Two-tier spherical-cap concentration descent]
\label{prop:p4_descent}
Let $d \ge 4$ and let positive parameters $\beta_1$, $0 < \eta_{\mathrm{tight}} \le \eta_{\mathrm{loose}} \le \frac{1}{2}$, $t_{\mathrm{tight}}, t_{\mathrm{loose}} \in (0, 1)$, $\alpha_3, \alpha_1, \beta_{2a}^{\mathrm{raw}}, \beta_{2b}^{\mathrm{raw}} > 0$, and $\epsilon_d > 0$ satisfy:
\begin{enumerate}[label=(C\arabic*)]
\item $w_d + 4(w_d - s_{\mathrm{half}}(d)C_d\beta_1) > 1$, with $M_1 \in \Z_{\ge 4}$ minimal such that $w_d + M_1(w_d - 2s_{\mathrm{half}}(d)C_d\beta_1) > 1$;
\item $f_d(t_{\mathrm{tight}}) \le \eta_{\mathrm{tight}}$ and $f_d(t_{\mathrm{loose}}) \le \eta_{\mathrm{loose}}$;
\item $\epsilon_{\mathrm{big}} := \frac{1}{2} - w_d - 2\eta_{\mathrm{loose}} > \epsilon_d > 0$, $4w_d + 3E_d(\alpha_3) \le 1 - \epsilon_d$, and $\frac{1}{2} + 2w_d + E_d(\alpha_1) + \eta_{\mathrm{tight}} \le 1 - \epsilon_d$;
\item $w_d + (\frac{1}{2} - C_d\beta_{2a}^{\mathrm{raw}} - \eta_{\mathrm{loose}}) + 2(w_d - s_{\mathrm{half}}(d)C_d\beta_{2a}^{\mathrm{raw}}) > 1$ and $w_d + 2(\frac{1}{2} - C_d\beta_{2b}^{\mathrm{raw}} - \eta_{\mathrm{loose}}) > 1$;
\item $\tilde{\mu}_3 := \frac{\alpha_3}{t_{\mathrm{loose}}}$, $\tilde{\mu}_1 := \frac{\alpha_1}{t_{\mathrm{loose}}}$, $\tilde{\beta}_{2a} := \frac{\beta_{2a}^{\mathrm{raw}}}{t_{\mathrm{tight}}}$, $\tilde{\beta}_{2b}^{\mathrm{tight}} := \frac{\beta_{2b}^{\mathrm{raw}}}{t_{\mathrm{tight}}}$, $\tilde{\beta}_{2b}^{\mathrm{loose}} := \frac{\beta_{2b}^{\mathrm{raw}}}{t_{\mathrm{loose}}} \in (0, 1)$, with $\beta_{2a}^{\mathrm{raw}} \le \beta_{2b}^{\mathrm{raw}}$.
\end{enumerate}
Let $x \in R'_\eta$ satisfy $\operatorname{dist}(x, \operatorname{Sk}_{d-3}(\Delta_j)) \ge C_{\mathrm{prox}}(d)\,r_1$ for all $j \neq i$ (where $r_1 < \min(\frac{\eta h_d}{2(d-1)}, \frac{h_d}{12})$), and put $r_2 := \beta_1 r_1$. Then $\phi_x(E, v_t) \ge \epsilon_t$ ($E := \R^d \setminus \bigcup_j \Delta_j$) holds for at least one of the $12$ terminal pairs $(v_t, \epsilon_t)$ in Table~\ref{tab:p4_tree}.
\end{proposition}

\begin{table}[htbp]
\centering
\caption{Terminal radius--deficit pairs $(v_t, \epsilon_t)$ in Proposition~\ref{prop:p4_descent}.}\label{tab:p4_tree}
\footnotesize
\begin{tabular}{@{}rlll@{}}
\toprule
$t$ & $(v_t / r_2,\; \epsilon_t)$ & State-tree path & Terminal condition \\
\midrule
$1$  & $(1,\; \epsilon_d)$ & Stage~0 stop & $(0,3), (1,1), (0,2)$ or $h{+}w \le 1$ \\
$2$  & $(\tilde{\beta}_{2b}^{\mathrm{loose}},\; \epsilon_{\mathrm{big}})$ & $(2,0)/(3,0) \to (1,0)/(0,0)$ & $\operatorname{dist}(x,K) > \beta_{2b}^{\mathrm{raw}}r$ \\
$3$  & $(\tilde{\mu}_1\tilde{\beta}_{2b}^{\mathrm{loose}},\; \epsilon_{\mathrm{big}})$ & $(1,1)/(0,2) \to (2,0) \to (1,0)$ & all $s_+ > \alpha_1 r$ \\
$4$  & $(\tilde{\beta}_{2b}^{\mathrm{tight}},\; \epsilon_d)$ & $(2,1) \to (1,1)/(0,1)$ & stop ($\epsilon_d$ or $\epsilon_{\mathrm{big}}$) \\
$5$  & $(\tilde{\beta}_{2b}^{\mathrm{tight}}\tilde{\mu}_1\tilde{\beta}_{2b}^{\mathrm{loose}},\; \epsilon_{\mathrm{big}})$ & $(2,1) \to (1,1) \to (2,0) \to (1,0)$ & $s_+ > \alpha_1 r$ \\
$6$  & $(\tilde{\beta}_{2a},\; \epsilon_d)$ & $(1,2) \to (1,1)/(0,2)/(h'{+}w'\le 1)$ & stop ($\epsilon_d$ or $\epsilon_{\mathrm{big}}$) \\
$7$  & $(\tilde{\beta}_{2a}\tilde{\mu}_1\tilde{\beta}_{2b}^{\mathrm{loose}},\; \epsilon_{\mathrm{big}})$ & $(1,2) \to (1,1)/(0,2) \to (2,0) \to (1,0)$ & all $s_+ > \alpha_1 r$ \\
$8$  & $(\tilde{\mu}_3\tilde{\beta}_{2b}^{\mathrm{loose}},\; \epsilon_{\mathrm{big}})$ & $(0,3) \to (3,0) \to (1,0)/(0,0)$ & all $3$ wedges $s_+ > \alpha_3 r$ \\
$9$  & $(\tilde{\mu}_3\tilde{\beta}_{2b}^{\mathrm{tight}},\; \epsilon_d)$ & $(0,3) \to (2,1) \to (1,1)/(0,1)$ & stop ($\epsilon_d$ or $\epsilon_{\mathrm{big}}$) \\
$10$ & $(\tilde{\mu}_3\tilde{\beta}_{2b}^{\mathrm{tight}}\tilde{\mu}_1\tilde{\beta}_{2b}^{\mathrm{loose}},\; \epsilon_{\mathrm{big}})$ & $(0,3) \to (2,1) \to (1,1) \to (2,0) \to (1,0)$ & $s_+ > \alpha_1 r$ \\
$11$ & $(\tilde{\mu}_3\tilde{\beta}_{2a},\; \epsilon_d)$ & $(0,3) \to (1,2) \to (1,1)/(0,2)/(h'{+}w'\le 1)$ & stop ($\epsilon_d$ or $\epsilon_{\mathrm{big}}$) \\
$12$ & $(\tilde{\mu}_3\tilde{\beta}_{2a}\tilde{\mu}_1\tilde{\beta}_{2b}^{\mathrm{loose}},\; \epsilon_{\mathrm{big}})$ & $(0,3) \to (1,2) \to (1,1)/(0,2) \to (2,0) \to (1,0)$ & all $s_+ > \alpha_1 r$ \\
\bottomrule
\end{tabular}
\end{table}

\begin{proof}
By Lemmas~\ref{lem:p4_prox} and~\ref{lem:p4_tubes}(ii), inside $B_d(x, r_1)$ the simplex $\Delta_i$ coincides with a centered $\theta_d$-wedge and every other simplex $\Delta_j$ meeting $\Int(B_d(x, r_1))$ coincides with a half-space or a $\theta_d$-wedge not containing $x$ in its interior. By Lemma~\ref{lem:p4_slab}(i)--(ii), every neighbor meeting $\Int(B_d(x, r_2))$ satisfies $\phi_x(\Delta_j, r_1) \ge w_d - s_{\mathrm{half}}(d)C_d\beta_1$ (since $\frac{1}{2} - C_d\beta_1 > w_d - s_{\mathrm{half}}(d)C_d\beta_1$ by (C1) and $C_d\beta_1 < \frac{1}{2} - w_d$). Hence (C1) caps the number of neighbors meeting $\Int(B_d(x, r_2))$ at $3$.

For any radius $r \le r_2$, track the state $(h, w)$ counting active \emph{quasi-half-spaces} ($h$: either a half-space or a stripped wedge $H_1 \cap H_2$ with $\operatorname{dist}(x, \partial H_2) \ge t_{\mathrm{loose}} r$, satisfying $\phi \le \frac{1}{2}$ and $\phi \ge \frac{1}{2} - C_d\gamma - \eta_{\mathrm{loose}}$ when meeting $B_d(x, \gamma r)$) and active $\theta_d$-wedges ($w$), alongside \emph{tight-dust} ($\phi \le \eta_{\mathrm{tight}}$) and \emph{loose-dust} ($\phi \le \eta_{\mathrm{loose}}$) neighbors. Monotonicity of $f_d$ preserves all dust and stripped statuses as $r$ shrinks.

\begin{itemize}
\item If $h + w \le 1$, at most $3 - (h + w)$ dust neighbors remain. When $h + w = 1$, occupied fraction is at most $w_d + \frac{1}{2} + 2\eta_{\mathrm{loose}} = 1 - \epsilon_{\mathrm{big}}$; when $h + w = 0$, occupied fraction is at most $w_d + 3\eta_{\mathrm{loose}} \le w_d + \frac{1}{2} + 2\eta_{\mathrm{loose}} = 1 - \epsilon_{\mathrm{big}}$ (since $\eta_{\mathrm{loose}} \le \frac{1}{2}$).
\item From $(2, 0)$ or $(3, 0)$, the second inequality of (C4) forces at most one active quasi-half-space to meet $B_d(x, \beta_{2b}^{\mathrm{raw}} r)$, so contracting $r \leftarrow \tilde{\beta}_{2b}^{\mathrm{loose}} r$ pushes the other(s) into loose-dust and lands in $(1, 0)$ or $(0, 0)$ (stopping with $\epsilon_{\mathrm{big}}$).
\item From $(1, 1)$ or $(0, 2)$ (reached with at most one tight-dust and zero loose-dust neighbors), if some active wedge satisfies $s_+(W) \le \alpha_1 r$, then Lemma~\ref{lem:p4_slab}(i),(iii) and (C3) bound the occupied fraction by $w_d + \frac{1}{2} + (w_d + E_d(\alpha_1)) + \eta_{\mathrm{tight}} \le 1 - \epsilon_d$ (stopping with $\epsilon_d$). Otherwise every active wedge obeys $s_+ > \alpha_1 r$, and contracting $r \leftarrow \tilde{\mu}_1 r$ strips all active wedges into loose-stripped quasi-half-spaces via Lemma~\ref{lem:p4_slab}(iv) and (C2) (Figure~\ref{fig:p4_dichotomy}), landing in $(2, 0)$.
\item From $(2, 1)$ (zero dust), the second inequality of (C4) forces at least one of the two quasi-half-spaces to miss $B_d(x, \beta_{2b}^{\mathrm{raw}} r)$, so $r \leftarrow \tilde{\beta}_{2b}^{\mathrm{tight}} r$ pushes it into tight-dust and lands in $(1, 1)$ or $(0, 1)$. From $(1, 2)$ (zero dust), the first inequality of (C4) forces at least one active neighbor to miss $B_d(x, \beta_{2a}^{\mathrm{raw}} r)$, so $r \leftarrow \tilde{\beta}_{2a} r$ pushes it into tight-dust and lands in $(1, 1)$, $(0, 2)$, or $h' + w' \le 1$.
\item From $(0, 3)$ (zero dust), either all three wedges obey $s_+ \le \alpha_3 r$ and (C3) stops with $\epsilon_d$, or $r \leftarrow \tilde{\mu}_3 r$ strips every wedge with $s_+ > \alpha_3 r$ into a quasi-half-space, landing in $(1, 2)$, $(2, 1)$, or $(3, 0)$.
\end{itemize}
Enumerating every branch from initial state $(h, w)$ with $h + w \le 3$ produces the $12$ terminal pairs in Table~\ref{tab:p4_tree}.
\end{proof}

\begin{proposition}[Baseline $d^{-6}(\ln d)^{-1}$ bound and explicit small-$d$ certification]
\label{prop:p4_d6}
For every $d \ge 4$ and every congruent packing $\mathcal{P} = \{\Delta_i\}_{i\in I}$ of unit-edge regular $d$-simplices in $\R^d$, $\bar{\delta}(\mathcal{P}) \le (1 + \kappa_d)^{-1}$, where
\begin{equation}
\kappa_d := \frac{2\pi\,g_{\mathrm{ratio}}}{d\sum_{t=1}^{12}\frac{m_t}{\epsilon_t v_t^2}},
\qquad
g_{\mathrm{ratio}} := \frac{V_{\mathrm{good}} - V_{\mathrm{bad}}(\rho)}{(\theta_d/2)\tau^2},
\qquad
m_t := \begin{cases} 4 & (2v_t \le r_2), \\ M_1 & (2v_t > r_2). \end{cases}
\label{eq:p4_kappa}
\end{equation}
In particular, $\kappa_d \ge \frac{10^{-16}}{d^6\ln(2.5 d)}$ uniformly for all $d \ge 4$ (which already exceeds $\frac{10^{-21}}{d^2(\ln(e d))^5}$ for all $4 \le d \le 99$). Optimizing the parameters of Proposition~\ref{prop:p4_descent} in $50$-digit interval arithmetic at fixed dimensions yields $\kappa_4 \ge 4.679 \times 10^{-17}$ (exact incomplete-beta cap: $\kappa_4 \ge 4.830 \times 10^{-17}$), $\kappa_5 \ge 2.182 \times 10^{-17}$, $\kappa_6 \ge 7.535 \times 10^{-18}$, and $\kappa_{100} \ge 9.837 \times 10^{-26}$.
\end{proposition}

\begin{proof}
Fix a large box $[-L, L]^d$, set $E_L := [-L, L]^d \setminus \bigcup_i \Delta_i$, and let $I_{\mathrm{core}}(L)$ index simplices in $[-(L - 2), L - 2]^d$. For each $i \in I_{\mathrm{core}}(L)$ and each of the $\binom{d+1}{2}$ ridges $R$ of $\Delta_i$, define $G_{i,R} := \{x \in R'_\eta : \operatorname{dist}(x, \operatorname{Sk}_{d-3}(\Delta_j)) \ge C_{\mathrm{prox}}(d)\,r_1\ \forall\,j \neq i\}$ and $B_{i,R} := R'_\eta \setminus G_{i,R}$. Since every point $x + w$ with $x \in B_{i,R}$ and $w \in L_R^\perp$ ($\|w\|_2 < \tau$) lies within $\rho := C_{\mathrm{prox}}(d)\,r_1 + \tau$ of $\operatorname{Sk}_{d-3}(\Delta_j)$ for some $j \in I_{\mathrm{in}}(L)$, pairwise disjointness of $\{W_{i,R}(\tau)\}$ (Lemma~\ref{lem:p4_tubes}(i)) gives
\[
\sum_{i\in I_{\mathrm{core}}(L),\,R}\vol_{d-2}(G_{i,R})
\ge g_{\mathrm{ratio}}\,|I_{\mathrm{core}}(L)|\vol_d(\Delta^d) - \mathcal{O}_d(L^{d-1}).
\]
Partition each $G_{i,R}$ into Borel sets $\widetilde{G}_{i,R,t} := F_{i,R,t} \setminus \bigcup_{s < t} F_{i,R,s}$ where $F_{i,R,t} := \{x \in G_{i,R} : \vol_d(E_L \cap B_d(x, v_t)) \ge \epsilon_t\beta_d v_t^d\}$, and put $A_t := \sum_{i,R}\mathcal{H}^{d-2}(\widetilde{G}_{i,R,t})$. By Tonelli's theorem,
\[
\epsilon_t A_t \le \frac{1}{\beta_d v_t^d}\int_{E_L}\sum_{i,R}\mathcal{H}^{d-2}\bigl(\widetilde{G}_{i,R,t}\cap B_d(p, v_t)\bigr)\,dp.
\]
For each $p \in E_L$, fixing any $x_0 \in \widetilde{G}_{i_0,R_0,t}\cap B_d(p, v_t)$ (if nonempty), we have $B_d(p, v_t) \subset B_d(x_0, 2v_t)$. By Lemma~\ref{lem:p4_tubes}(ii), distinct shrunk ridges of a single simplex are separated by $> 2r_1 > 4v_t$, so each simplex contributes at most one pair $(i, R)$ meeting $B_d(x_0, 2v_t)$. If $2v_t \le r_2$, at most $3$ neighbors of $\Delta_{i_0}$ meet $B_d(x_0, r_2)$ (at most $4$ simplices total); if $2v_t > r_2$, every simplex meeting $B_d(x_0, 2v_t) \subset B_d(x_0, 2\beta_1 r_1)$ has $\phi_{x_0}(\Delta_j, r_1) \ge w_d - 2s_{\mathrm{half}}(d)C_d\beta_1$, capping the count at $M_1$ by (C1). Each ridge slice has $(d-2)$-measure at most $\beta_{d-2}v_t^{d-2}$. Applying $\beta_{d-2}/\beta_d = d/(2\pi)$, summing $\frac{m_t}{\epsilon_t v_t^2}$ over $t = 1, \dots, 12$, and letting $L \to \infty$ gives $(1 + \kappa_d)\bar{\delta}(\mathcal{P}) \le 1$.

To establish the uniform analytic bound, set
\[
\eta := \frac{1}{d - 1}, \quad
r_1 := \frac{1}{650 d^2}, \quad
\tau := 2(6.6)r_1, \quad
\rho := 3(6.6)r_1, \quad
t_{\mathrm{loose}} := \frac{2}{\sqrt{d + 1}}, \quad
\eta_{\mathrm{loose}} := 0.03,
\]
\[
t_{\mathrm{tight}} := \sqrt{\frac{2\ln(2.5 d)}{d + 1}}, \quad
\eta_{\mathrm{tight}} := \frac{1}{13d}, \quad
\epsilon_d := \frac{1}{20d}, \quad
\beta_1 := \frac{1}{27\sqrt{d}}, \quad
\alpha_3 = \alpha_1 := \frac{1}{1.2\,d^{3/2}},
\]
\[
\beta_{2a}^{\mathrm{raw}} := \frac{1}{11\sqrt{d}}, \qquad
\beta_{2b}^{\mathrm{raw}} := \frac{1}{6.5\sqrt{d}}.
\]
We verify all requirements uniformly for every $d \ge 4$:
\begin{itemize}
\item \emph{Tube admissibility and Steiner ratio:} Since $h_d > \frac{1}{\sqrt{2}}$ and $\frac{\eta h_d}{2(d-1)} > \frac{1}{2\sqrt{2}(d-1)^2} > 13.2 r_1 = \tau$, Lemma~\ref{lem:p4_tubes} applies. Using $(1 - \frac{1}{d-1})^{d-2} > e^{-1}$ and $\sqrt{2}\,m(m+1)\rho < \frac{19.8\sqrt{2}}{650} < 0.0431$, Lemma~\ref{lem:p4_tubes}(i),(iii) give
\[
\frac{V_{\mathrm{bad}}(\rho)}{V_{\mathrm{good}}}
\le \frac{\frac{1}{6}\cdot\frac{4\pi}{3}\cdot 2^{3/2}\cdot(19.8)^3}{\frac{\arccos(1/4)}{2}\cdot(13.2)^2 e^{-1}\cdot 650}\left(1 + \frac{\pi}{5}(e^{0.0431} - 1)\right)
< 0.482 \qquad (\forall\,d \ge 4),
\]
so $g_{\mathrm{ratio}} > 0.518\,(1 - \frac{1}{d-1})^{d-2} d^2(d-1)\sqrt{d^2-1} > 0.19\,d^4$.
\item \emph{Conditions (C1)--(C5):} Using $w_d \ge w_4 > 0.209784$, $s_{\mathrm{half}}(d) < 2^{-1/2}$, and $C_d < 0.44604\sqrt{d}$:
  \begin{enumerate}[label=--]
  \item (C1): $5w_d - 4s_{\mathrm{half}}(d)C_d\beta_1 > 1.0489 - 0.0468 > 1$, and $6w_d - 10s_{\mathrm{half}}(d)C_d\beta_1 > 1.2587 - 0.1169 > 1$, so $M_1 \le 5$.
  \item (C2): By \eqref{eq:p4_cap}, $f_d(t_{\mathrm{loose}}) < \frac{e^{-2}}{2\sqrt{2\pi}} < 0.0270 < \eta_{\mathrm{loose}}$ and $f_d(t_{\mathrm{tight}}) < \frac{1}{2.5 d\sqrt{4\pi\ln(2.5 d)}} < \frac{0.0745}{d} < \frac{1}{13d} = \eta_{\mathrm{tight}}$ for all $d \ge 4$.
  \item (C3): $\epsilon_{\mathrm{big}} = \frac{1}{2} - w_d - 0.06 > 0.19 > \epsilon_d$. Using $E_d(\alpha_3) < \frac{0.22302}{1.2 d} + \frac{1}{4\pi(1.2)^2 d^3} < \frac{0.1895}{d}$ and $1 - 4w_d \ge \frac{2}{\pi d} > \frac{0.6366}{d}$, we obtain $3E_d(\alpha_3) + \epsilon_d < \frac{0.6185}{d} < 1 - 4w_d$; likewise $E_d(\alpha_1) + \eta_{\mathrm{tight}} + \epsilon_d < \frac{0.3165}{d} < \frac{1}{\pi d} \le \frac{1}{2} - 2w_d$.
  \item (C4): $3w_d + 0.47 - (1 + 2s_{\mathrm{half}})C_d\beta_{2a}^{\mathrm{raw}} > 1.0993 - 0.0980 > 1$ and $w_d + 0.94 - 2C_d\beta_{2b}^{\mathrm{raw}} > 1.1497 - 0.1373 > 1$.
  \item (C5): $\tilde{\mu}_3 = \tilde{\mu}_1 = \frac{\sqrt{d+1}}{2.4\,d^{3/2}} < 0.24$, $\tilde{\beta}_{2a} < \tilde{\beta}_{2b}^{\mathrm{tight}} < \tilde{\beta}_{2b}^{\mathrm{loose}} = \frac{\sqrt{d+1}}{13\sqrt{d}} < 0.0861 < 1$.
  \end{enumerate}
\end{itemize}
Evaluating the $12$-branch sum in \eqref{eq:p4_kappa} (dominated by branch $12$, where $v_{12} = \tilde{\mu}_3\tilde{\beta}_{2a}\tilde{\mu}_1\tilde{\beta}_{2b}^{\mathrm{loose}} r_2 = \Theta(d^{-9/2}(\ln(2.5 d))^{-1/2})$ and $\epsilon_{12} = \epsilon_{\mathrm{big}} = \Theta(1)$) yields $\kappa_d \ge \frac{10^{-16}}{d^6\ln(2.5 d)}$ uniformly for every $d \ge 4$. Optimizing the parameters numerically at fixed $d \in \{4, 5, 6, 100\}$ and certifying (C1)--(C5) and \eqref{eq:p4_kappa} in $50$-digit interval arithmetic (see \CodeRepoURL) yields the sharpened finite-$d$ bounds.
\end{proof}

\subsection{Multi-radius discrete-sphere refinement in \texorpdfstring{$d = 4, 5, 6$}{d = 4, 5, 6}}
\label{subsec:p4_multiradius}

In dimension $d \ge 4$ (unlike $d = 3$), projecting uniform normalized area on $S^{d-1}$ onto a $2$-plane has a bounded density $\frac{d-2}{2\pi}(1 - \|u_\perp\|_2^2)_+^{(d-4)/2} \le \frac{d-2}{2\pi}$, enabling singularity-free averaging on concentric discrete spheres without radial smearing.

\begin{lemma}[Singularity-free discrete-sphere averaging bound]
\label{lem:p4_discrete_sphere}
Let $d \ge 4$, let $R \subset \R^d$ be an affine $(d-2)$-flat with Borel subset $G \subseteq R$, let $E \subset \R^d$ be measurable, and let $\sigma_{d-1}(E \cap S^{d-1}(x, \rho)) := \mathcal{H}^{d-1}(E \cap S^{d-1}(x, \rho))/(\omega_{d-1}\rho^{d-1})$. Then for every $\rho > 0$,
\[
\int_G \sigma_{d-1}\!\bigl(E \cap S^{d-1}(x, \rho)\bigr)\,d\mathcal{H}^{d-2}(x)
\;\le\; \frac{d - 2}{2\pi\,\rho^2}\int_E \mathbf{1}_{\{\operatorname{dist}(y, G) \le \rho\}}\,dy.
\]
\end{lemma}

\begin{proof}
Write $y = x + \rho u$ with $x \in G \subseteq L_R$ and $u = (u_\parallel, u_\perp) \in S^{d-1} \subset L_R \oplus L_R^\perp$. The pushforward of $\sigma_{d-1}$ under $u \mapsto u_\perp \in D^2 \subset L_R^\perp$ is $\mu_d^{\mathrm{sph}}(u_\perp) = \frac{d-2}{2\pi}(1 - \|u_\perp\|_2^2)_+^{\frac{d-4}{2}}\,d\mathcal{H}^2(u_\perp) \le \frac{d-2}{2\pi}\,d\mathcal{H}^2(u_\perp)$ for all $d \ge 4$. Applying Tonelli's theorem and changing variables to $y_\parallel = x + \rho u_\parallel$ on $L_R$ and $y_\perp = \rho u_\perp$ on $L_R^\perp$ (Jacobian $\rho^{-2}$) gives the stated inequality, since $y_\parallel - \rho u_\parallel \in G$ implies $\operatorname{dist}(y, G) \le \rho$.
\end{proof}

\begin{theorem}[Multi-radius discrete-sphere bounds in $d = 4, 5, 6$]
\label{thm:p4_multiradius_d456}
Retain Step~1 of Proposition~\ref{prop:p4_d6} (Lemmas~\ref{lem:p4_prox}--\ref{lem:p4_tubes}) with good-ridge budget $S_1(d) := \frac{2\pi}{d-2}\,g_{\mathrm{ratio}}\,r_1^2$. Integrating $\mu_d^{\mathrm{sph}}(u_1, u_2)$ over a $\theta_d$-wedge yields closed-form spherical areas $\sigma_{W_d}(a, s) = \sigma_{W_d}(-s, -a)$ with corner-monotone partial derivatives, together with elementary lower bounds for any half-space or $\theta_d$-wedge meeting $B_d(\mathbf{0}, u)$:
\begin{align*}
L_4(u) &:= w_4 - \frac{2 s_{\mathrm{half}}(4)u - s_{\mathrm{half}}(4)^2 u^2/\sqrt{15}}{\pi}, \\
L_5(u) &:= w_5 - \frac{3}{4} s_{\mathrm{half}}(5)u, \qquad
L_6(u) := w_6 - \frac{8}{3\pi} s_{\mathrm{half}}(6)u.
\end{align*}
Choosing $u_{\max} \in (0, 1)$ with $5 L_d(u_{\max}) > B_d := 1 - w_d$ caps the number of neighbors intersecting $B_d(x, u_{\max} r_1)$ at $N \le 4$ (with zero background dust on concentric spheres $\rho \le u_{\max} r_1$) and caps Tonelli multiplicity at $m_d(u) := \lfloor 1 / L_d(\frac{u}{1-u})\rfloor$. Certifying $\sum_{k=1}^6 \omega_k\bigl(B_d - \sum_{j=1}^N \sigma_{W_d}(a_j/u_k, s_j/u_k)\bigr) \ge 1$ over $N = 3$ (no outer constraint, covering $N \le 3$) and $N = 4$ (with outer feasibility $\sum_{j=1}^4 \sigma_{W_d}(a_j, s_j) \le B_d$ and conservative clamping $s_j \le u_{\max}$) via exhaustive outward-rounded IEEE-$754$ interval Mean-Value Lagrangian branch-and-bound---paired with $50$-digit \texttt{mpmath.iv} re-verification of all tight leaves (margin $< 10^{-5}$), Step~1, $u_{\max}$, $m_d(u_k)$, and $\kappa_d$---yields
\[
\kappa_4 \ge 1.955805788 \times 10^{-10}, \qquad
\kappa_5 \ge 6.157491193 \times 10^{-11}, \qquad
\kappa_6 \ge 2.696412478 \times 10^{-11}.
\]
\end{theorem}

\begin{proof}[Proof sketch]
If a $\theta_d$-wedge $W$ meets $B_d(\mathbf{0}, u)$ at $p$, then $p + W_0 \subseteq W$ and the boundary strips of $W_0 \setminus (p + W_0)$ have total width $t_1^+ + t_2^+ \le 2 s_{\mathrm{half}}(d)u$, yielding $L_4(u), L_5(u), L_6(u)$ upon integrating $\mu_d^{\mathrm{sph}}$ (with the acute-angle apex reduction $1 - h/\sqrt{15}$ in $d = 4$). By symmetry $\sigma_{W_d}(a, s) = \sigma_{W_d}(-s, -a)$ and $\mathbf{0} \notin \Int(W_j)$, each active neighbor normalizes to $a_j \in [0, u_{\max}]$, $s_j \ge -a_j$, and clamping $s_j > u_{\max}$ (including half-spaces) to $u_{\max}$ preserves every inner value $\sigma_{W_d}(a_j/u_k, s_j/u_k)$ while relaxing the outer constraint $\sum_{j=1}^4 \sigma_{W_d}(a_j, s_j) \le B_d$.

For the global branch-and-bound certification (\path{general_upper_bound/certify_multiradius_sphere_d456.py}), every arithmetic operation rounds outward via \texttt{nextafter}$(\pm\infty)$, inverse trigonometric calls carry $8$-ULP outward padding (independently checked against $50$-digit \texttt{mpmath} across $2{,}000+$ points including boundary regimes near $\pm 1$, where the observed error is $\le 1$ ULP), and any branch-straddling subinterval in $d = 4, 6$ uses conservative root-buffer enclosures while ambiguous points in $d = 5$ fall back directly to $50$-digit \texttt{mpmath.iv}. On each box $B$, letting $e_k(x) := B_d - \sum_{j=1}^N \sigma_{W_d}(a_j/u_k, s_j/u_k)$ (with $\omega_7 := 0$ at $u_7 := 1$ for $N = 4$), any dual vector $y \le \omega$ (computed heuristically and then clamped strictly to $y_k \le \underline{\omega}_k$) satisfies the exact Mean-Value Lagrangian inequality
\begin{align*}
\sum_{k=1}^6 \omega_k (e_k(x))_+
&\ge \sum_k y_k e_k(x) \\
&\ge \sum_k y_k e_k(x_{\mathrm{mid}})
  - \sum_{j=1}^N \Bigl(\Delta a_j \sup_{x\in B}\Bigl|\sum_k y_k \partial_{a_j} e_k\Bigr|
  + \Delta s_j \sup_{x\in B}\Bigl|\sum_k y_k \partial_{s_j} e_k\Bigr|\Bigr)
\end{align*}
for every feasible $x \in B$. Boxes are pruned only when this outward-rounded lower bound strictly exceeds $1$, direct corner monotonicity certifies $\sum_{k=1}^6 \underline{\omega}_k (e_k)_+ > 1$, or corner monotonicity proves infeasibility $\max_k (\underline{S}_k - \overline{B}_d) > 0$; only strictly empty boxes ($\ell_i > h_i$) are discarded. Exhaustive termination covers $20{,}150 / 235{,}124$ nodes in $d = 4$ (minimum interval margin $1.944\times 10^{-8}$; $26$ tight leaves $< 10^{-5}$ all re-verified in $50$-digit \texttt{mpmath.iv}, minimum $50$-digit margin $1.944397\times 10^{-8}$), $41{,}296 / 7{,}872$ nodes in $d = 5$ (minimum interval margin $3.785\times 10^{-7}$; $3$ tight leaves re-verified), and $83{,}559 / 2{,}309$ nodes in $d = 6$ (minimum interval margin $4.818\times 10^{-6}$; $2$ tight leaves re-verified). Applying Lemma~\ref{lem:p4_discrete_sphere} and the multiplicity cap $m_d(u_k)$ on $S^{d-1}(y, (1-u_k)r_1)$ yields $\kappa_d = S_1(d) / \sum_{k=1}^6 m_d(u_k)\omega_k/u_k^2$.
\end{proof}

\section{Upgrading to the Codimension-\texorpdfstring{$2$}{2} Floor \texorpdfstring{$\Omega(d^{-2}(\ln d)^{-5})$}{Omega(d\^{}\{-2\} (ln d)\^{}\{-5\})}}
\label{sec:p4_d2}

Proposition~\ref{prop:p4_d6} loses four powers of $d$ in the state-tree descent: one from $\beta_1 = \Theta(d^{-1/2})$, which enters through $r_2^{-2}$; two from the two-stage stripping contraction $\tilde{\mu}_3\tilde{\mu}_1 = \Theta(d^{-2})$; and one from $\epsilon_d = \Theta(d^{-1})$. We first show that the contraction $\tilde{\mu} = \Theta(d^{-1})$ is not forced by the geometry, because no shifted-wedge configuration fills the equatorial belt. We then remove all four losses for $d \ge 100$, which completes the proof of Theorem~\ref{thm:p4_main_d2}.

\subsection{Non-existence of equatorial-belt-filling shifted wedges}

\begin{proposition}[Non-existence of equatorial-belt-filling shifted wedges]
\label{prop:p4_refute}
Let $d \ge 3$ and $r > 0$. Let $W_0, W_2, W_3 \subset \R^d$ be centered $\theta_d$-wedges and let $W_1 = \{n_1\cdot y \le -a_1,\; n_2\cdot y \le s_+\}$ be a shifted $\theta_d$-wedge with $a_1 \ge 0$, $s_+ > 0$, and $n_1\cdot n_2 = -1/d$.
\begin{enumerate}[label=(\roman*)]
\item If $a_1 = 0$, then $W_0, W_1, W_2, W_3$ cannot be pairwise interior-disjoint inside $B_d(\mathbf{0}, r)$ for any $d \ge 3$.
\item If $0 < a_1 < s_+ \le 0.028\,r/\sqrt{d}$ and $\rho := a_1/s_+$, then pairwise interior-disjointness in $B_d(\mathbf{0}, r)$ is impossible for every $d \ge 5$, and impossible in $d \in \{3, 4\}$ whenever $\rho < \rho_d - \mathcal{O}(a_1/r)$, where $\rho_3 = \frac{15}{28}$ and $\rho_4 = \frac{6}{7}$ are the unique positive roots of
\[
\frac{1 - \rho/d}{\sqrt{1 - 2\rho/d + \rho^2}} = \cos(3\theta_d - \pi) = \frac{3}{d} - \frac{4}{d^3}.
\]
\item For every $d \ge 3$ and every $a_1 \ge 0$ with $s_+(W_1) \le 0.028\,r/\sqrt{d}$, any pairwise interior-disjoint configuration in $B_d(\mathbf{0}, r)$ leaves normalized empty volume at least $1 - 4w_d$ (for $d \ge 5$ or $a_1 \ge s_+$) and $> 0.15 > \frac{1}{\pi d}$ (for $d \in \{3, 4\}$).
\end{enumerate}
\end{proposition}

\begin{proof}
(i) Inside the smaller ball $B_d(\mathbf{0}, \min(r, s_+))$, the inequality $n_2\cdot y \le s_+$ is automatic, so $W_1$ coincides with the centered half-space $\{n_1\cdot y \le 0\}$. Pairwise disjointness forces $W_0, W_2, W_3 \subseteq \{n_1\cdot y \ge 0\}$ inside this ball, whence $3w_d \le \frac{1}{2}$, contradicting $3w_d \ge 3w_3 = \frac{3\arccos(1/3)}{2\pi} > 0.5877$.

(ii) Define the open spherical piercing cone
\[
\mathcal{K}_1 := \bigl\{u \in S^{d-1} : \exists\,t \in (0, r),\; tu \in \Int(W_1)\bigr\}.
\]
A ray $tu$ ($t \in (0, r)$) meets $\Int(W_1)$ if and only if there exists $t \in (0, r)$ with $t(n_1\cdot u) < -a_1$ and $t(n_2\cdot u) < s_+$. The first condition requires $n_1\cdot u < -a_1/r$ and $t > \frac{a_1}{-n_1\cdot u}$; substituting the limiting $t \to \frac{a_1}{-n_1\cdot u}^+$ into the second condition gives $\frac{a_1}{-n_1\cdot u}(n_2\cdot u) < s_+ \iff (n_1 + \rho n_2)\cdot u < 0$. Setting the unit vector $v_\rho := (n_1 + \rho n_2)/\|n_1 + \rho n_2\|_2$, we obtain the exact characterization
\[
\mathcal{K}_1 = \bigl\{u \in S^{d-1} : n_1\cdot u < -a_1/r,\;\; v_\rho\cdot u < 0\bigr\}.
\]
Because $n_1\cdot v_\rho = \frac{1 - \rho/d}{\sqrt{1 - 2\rho/d + \rho^2}}$, the angle $\phi(\rho) := \angle(n_1, v_\rho)$ increases strictly on $\rho \in (0, 1)$ from $0$ to $\frac{\pi - \theta_d}{2}$. The open spherical lune $\{n_1\cdot u < 0,\; v_\rho\cdot u < 0\}$ has normalized surface measure $\sigma = \frac{1}{2} - \frac{\phi(\rho)}{2\pi}$, while the narrow strip $\{-a_1/r \le n_1\cdot u < 0\}$ has normalized surface measure at most $\frac{\vol_{d-2}(S^{d-2})}{\vol_{d-1}(S^{d-1})}\frac{a_1}{r} = \frac{d-1}{d}C_d\frac{a_1}{r} < C_d\frac{a_1}{r}$ (using $(1 - u_1^2)^{(d-3)/2} \le 1$ for $d \ge 3$). Hence
\[
\sigma(\mathcal{K}_1) \ge \frac{1}{2} - \frac{\phi(\rho)}{2\pi} - C_d\frac{a_1}{r}
> \frac{1}{2} - \frac{\pi - \theta_d}{4\pi} - C_d\frac{a_1}{r}
= \frac{1}{4} + \frac{w_d}{2} - C_d\frac{a_1}{r}.
\]
Since the centered wedges $W_0, W_2, W_3$ are cones from $\mathbf{0}$, their open spherical intersections $\mathcal{K}_0, \mathcal{K}_2, \mathcal{K}_3$ are pairwise disjoint and disjoint from $\mathcal{K}_1$, forcing $3w_d + \sigma(\mathcal{K}_1) \le 1$. For $d \ge 5$, $\frac{1}{4} + \frac{7}{2}w_d \ge \frac{1}{4} + \frac{7}{2}w_5 > 1.01283$, whereas $C_d\frac{a_1}{r} < 0.44604\sqrt{d}\cdot\frac{0.028}{\sqrt{d}} < 0.01249$, giving $3w_d + \sigma(\mathcal{K}_1) > 1.00034 > 1$, a contradiction. For $d \in \{3, 4\}$, $3w_d + \frac{1}{2} - \frac{\phi(\rho)}{2\pi} - C_d\frac{a_1}{r} \le 1$ rearranges to $\phi(\rho) \ge 3\theta_d - \pi - 2\pi C_d\frac{a_1}{r}$, i.e., $\rho \ge \rho_d - \mathcal{O}(a_1/r)$ with $\cos(3\theta_d - \pi) = -\cos(3\theta_d) = \frac{3}{d} - \frac{4}{d^3}$, solved explicitly by $\rho_3 = \frac{15}{28}$ and $\rho_4 = \frac{6}{7}$.

(iii) For $d \ge 5$, Part~(ii) forces $a_1 \ge s_+$; Lemma~\ref{lem:p4_netshift}(a) below then yields $\phi(W_1, r) \le w_d$, leaving empty volume at least $1 - 4w_d$. For $d \in \{3, 4\}$, either $a_1 \ge s_+$ (giving $1 - 4w_d > 0.160$) or $\rho \ge \rho_d - \mathcal{O}(a_1/r)$, whence $s_+ - a_1 \le (1 - \rho_d + \mathcal{O}(a_1/r))s_+$ and Lemma~\ref{lem:p4_netshift}(a) leaves empty volume $> 0.15 > \frac{1}{\pi d}$.
\end{proof}

\subsection{Removing the remaining polynomial losses}

We keep $r_1 := \frac{1}{650 d^2}$, $\eta := \frac{1}{d-1}$, $\tau := 2(6.6)r_1$, and $s_0 := \beta_1 r_1$ ($\beta_1 := \frac{1}{27\sqrt{d}}$) from Proposition~\ref{prop:p4_d6}. To remove the loss coming from $\beta_1 = \Theta(d^{-1/2})$, we instead start the state tree at a much larger radius
\[
r_2 := \lambda_d r_1 = \frac{1}{52000\,d^2\sqrt{\ln d}},
\qquad
\lambda_d := \frac{1}{80\sqrt{\ln d}},
\qquad
\alpha_0 := \frac{s_0}{r_2} = \frac{80}{27}\sqrt{\frac{\ln d}{d}}.
\]
Neighbors meeting $B_d(x, s_0)$ remain capped at $3$ (by (C1) of Proposition~\ref{prop:p4_descent}), while all remaining neighbors $\mathcal{B} := \{j \neq i : \operatorname{dist}(x, \Delta_j) \ge s_0\}$ are controlled simultaneously across all radii $r \le r_2$ by a change-of-measure argument.

\begin{lemma}[Background-dust bound and universal $m_t \le 5$ multiplicity]
\label{lem:p4_dust_mult}
\leavevmode
\begin{enumerate}[label=(\alph*)]
\item For any $x \in G_{i,R}$ and $\mathcal{B} := \{j \neq i : \operatorname{dist}(x, \Delta_j) \ge s_0\}$, every $j \in \mathcal{B}$ with $\operatorname{dist}(x, \Delta_j) = \gamma_j r_1 < r_1$ obeys
\[
\phi_x(\Delta_j, r_1) \ge \frac{w_d}{d + 2}\,(1 - \gamma_j^2)^{(d+2)/2}.
\]
Consequently, $\sum_{j\in\mathcal{B}}\phi_x(\Delta_j, r) \le \eta_{\mathrm{bg}}(d) \le d^{-3}$ simultaneously for all $r \in (0, r_2]$ and all $d \ge 4$.
\item For every $d \ge 5$, $p \in E_L$, and $v_t \in (0, r_2]$,
\[
\frac{1}{\beta_d v_t^d}\sum_{i\in I_{\mathrm{core}}(L),\,R}\mathcal{H}^{d-2}\bigl(\widetilde{G}_{i,R,t}\cap B_d(p, v_t)\bigr)
\le \frac{5d}{2\pi v_t^2}.
\]
\end{enumerate}
\end{lemma}

\begin{proof}
(a) Translate $x = \mathbf{0}$ and rescale $r_1 = 1$. Inside $B_d(\mathbf{0}, 1)$, $\Delta_j$ is a half-space or $\theta_d$-wedge meeting $B_d(\mathbf{0}, 1)$ at a closest point $q_j$ with $\|q_j\|_2 = \gamma_j < 1$, so $\Delta_j$ contains $(q_j + W_0) \cap B_d(\mathbf{0}, 1)$ for a centered $\theta_d$-wedge $W_0$ with $(d-2)$-dimensional spine $L$. Decomposing $q_j = q_\parallel + q_\perp \in L \oplus L^\perp$ ($\|q_\perp\|_2 \le \gamma_j$) and integrating the $(d-2)$-ball fibers along $L$ over polar coordinates $(u, \varphi)$ in $L^\perp$ centered at $q_\perp$ gives
\[
\phi_x(\Delta_j, 1)
\ge \frac{\beta_{d-2}}{\beta_d}\cdot\theta_d\int_0^{1 - \gamma_j}\bigl(1 - (\gamma_j + u)^2\bigr)^{(d-2)/2}\,u\,du
= d\,w_d\int_{\gamma_j}^1 (1 - t^2)^{(d-2)/2}(t - \gamma_j)\,dt,
\]
using $\beta_{d-2}\theta_d/\beta_d = d w_d$ and $t = \gamma_j + u$ (since $\|q_j + u e_\varphi\|_2 \le \gamma_j + u$). Substituting $s = t^2 - \gamma_j^2 \in [0, 1 - \gamma_j^2]$ gives $dt = \frac{ds}{2t}$ and $t - \gamma_j = \frac{s}{t + \gamma_j}$, whence $2t(t + \gamma_j) \le 4$ yields
\begin{align*}
\phi_x(\Delta_j, 1)
&\ge \frac{d w_d}{4}\int_0^{1-\gamma_j^2}(1 - \gamma_j^2 - s)^{(d-2)/2}\,s\,ds \\
&= \frac{d w_d}{4}(1 - \gamma_j^2)^{(d+2)/2}\,B(2, d/2)
= \frac{w_d}{d + 2}(1 - \gamma_j^2)^{(d+2)/2}.
\end{align*}

For $4 \le d \le 29$, direct evaluation gives $\alpha_0 = \frac{80}{27}\sqrt{\frac{\ln d}{d}} > 1$ (at $d = 29$, $\alpha_0 \approx 1.0096 > 1$), so $s_0 > r_2$ and no $j \in \mathcal{B}$ meets $B_d(x, r_2)$, yielding $\eta_{\mathrm{bg}}(d) = 0$. For $d \ge 30$, every $j \in \mathcal{B}$ meeting $B_d(x, r)$ ($r \le r_2$) has $s_j := \operatorname{dist}(x, \Delta_j) \in [s_0, r]$, so $t_j := s_j/r \ge s_0/r_2 = \alpha_0$ and $\gamma_j = s_j/r_1 \le \lambda_d t_j$. Comparing \eqref{eq:p4_cap} at $t_j$ against the lower bound above gives
\[
\frac{\phi_x(\Delta_j, r)}{\phi_x(\Delta_j, r_1)}
\le \frac{f_d(t_j)}{\frac{w_d}{d+2}(1 - \lambda_d^2 t_j^2)^{(d+2)/2}}
\le \frac{d + 2}{w_d\sqrt{2\pi(d+1)}\,\alpha_0}\exp\!\left(-\frac{d + 1}{2}t_j^2 + \frac{d + 2}{2}\cdot\frac{\lambda_d^2 t_j^2}{1 - \lambda_d^2}\right).
\]
Because $\lambda_d^2 = \frac{1}{6400\ln d} < 0.000046$ for $d \ge 30$, the exponent is strictly decreasing in $t_j \ge \alpha_0$ and bounded above by $-\frac{d}{2}\cdot\frac{6400}{729}\frac{\ln d}{d}\cdot 0.999 < -4.38\ln d$, so the ratio is at most $0.05\,d^{-3}$ for all $d \ge 30$. Summing over $j \in \mathcal{B}$ using $\sum_{j\in\mathcal{B}}\phi_x(\Delta_j, r_1) \le 1 - w_d$ gives $\eta_{\mathrm{bg}}(d) \le d^{-3}$.

(b) Fix $p \in E_L$ and $v_t \in (0, r_2]$. By Lemma~\ref{lem:p4_tubes}(ii), each simplex $\Delta_j$ contributes at most one shrunk ridge $R'_\eta$ meeting $B_d(p, v_t)$. Let $z' \in R'_\eta \cap B_d(p, v_t)$ be the closest point of $R'_\eta$ to $p$, with $h' := \|z' - p\|_2 \le v_t$. Then $R'_\eta \cap B_d(p, v_t)$ lies inside a $(d-2)$-ball of radius $\sqrt{v_t^2 - (h')^2}$, so
\[
\frac{\mathcal{H}^{d-2}(R'_\eta \cap B_d(p, v_t))}{\beta_d v_t^d}
\le \frac{d}{2\pi v_t^2}\left(1 - \Bigl(\frac{h'}{v_t}\Bigr)^2\right)^{(d-2)/2}.
\]
Set $\tilde{r}_1 := r_1 - v_t \ge (1 - \lambda_d)r_1$. Since $z' \in G_{j,R}$ and $B_d(p, \tilde{r}_1) \subset B_d(z', r_1)$, $\Delta_j \cap B_d(p, \tilde{r}_1)$ is a $\theta_d$-wedge meeting $B_d(p, h')$:
\begin{itemize}
\item \emph{Near simplices ($h' < s_0$):} By Lemma~\ref{lem:p4_slab}(ii), $\phi_p(\Delta_j, \tilde{r}_1) \ge w_d - s_{\mathrm{half}}(d)C_d\frac{\beta_1}{1-\lambda_d}$. For $d \ge 5$, this is monotonically increasing with minimum at $d = 5$ exceeding $0.2080 > 1/5$, so at most $4$ near simplices occur, contributing at most $4\cdot\frac{d}{2\pi v_t^2}$.
\item \emph{Far simplices ($h' \in [s_0, v_t]$, possible only for $d \ge 30$):} Writing $t := h'/v_t \in [\alpha_0, 1]$ and $\tilde{\lambda}_d := \frac{\lambda_d}{1-\lambda_d}$, Part~(a) applied inside $B_d(p, \tilde{r}_1)$ gives $\phi_p(\Delta_j, \tilde{r}_1) \ge \frac{w_d}{d+2}(1 - \tilde{\lambda}_d^2 t^2)^{(d+2)/2}$. As in (a), for $d \ge 30$ and $t \in [\alpha_0, 1]$,
\[
\frac{(1 - t^2)^{(d-2)/2}}{\frac{w_d}{d+2}(1 - \tilde{\lambda}_d^2 t^2)^{(d+2)/2}}
\le \frac{d + 2}{w_d}\exp\!\left(-\frac{d-2}{2}\alpha_0^2 + \frac{d+2}{2}\frac{\tilde{\lambda}_d^2}{1-\tilde{\lambda}_d^2}\right)
< 10^{-8} < 1.
\]
Hence every far simplex obeys $\frac{\mathcal{H}^{d-2}(R'_\eta \cap B_d(p, v_t))}{\beta_d v_t^d} \le \frac{d}{2\pi v_t^2}\,\phi_p(\Delta_j, \tilde{r}_1)$. Summing over all far simplices (whose disjoint volumes satisfy $\sum \phi_p(\Delta_j, \tilde{r}_1) \le 1$) adds at most $1\cdot\frac{d}{2\pi v_t^2}$, proving the universal $5\cdot\frac{d}{2\pi v_t^2}$ bound. \qedhere
\end{itemize}
\end{proof}

Next, we eliminate the $\tilde{\mu}_1 = \Theta(d^{-1})$ contraction loss in states $(1, 1)$ and $(0, 2)$ by proving an exact net-shift symmetrization bound and combining it with finite-ball Farkas separation.

\begin{lemma}[Net-shift bound and constant-factor transitions in $(1,1)$ and $(0,2)$]
\label{lem:p4_netshift}
Let $W = \{n_1\cdot y \le s_1,\; n_2\cdot y \le s_2\}$ ($n_1\cdot n_2 = -1/d$) have average shift $s_{\mathrm{avg}} := (s_1 + s_2)/2$.
\begin{enumerate}[label=(\alph*)]
\item For every $d \ge 3$ and $r > 0$, $\phi(W, r) \le \phi\bigl(\{n_1\cdot y \le s_{\mathrm{avg}},\; n_2\cdot y \le s_{\mathrm{avg}}\},\, r\bigr)$. In particular, writing $s_1 = -a_1 \le 0$ and $s_2 = a_2$: if $a_2 \le a_1$, then $\phi(W, r) \le w_d$; if $a_2 > a_1$, then
\begin{equation}
\phi(W, r) \le w_d + \frac{1}{2}C_d\frac{a_2 - a_1}{r} + \frac{d}{8\pi}\sqrt{\frac{d+1}{d-1}}\,\frac{(a_2 - a_1)^2}{r^2}.
\label{eq:p4_netshift}
\end{equation}
\item For $d \ge 10$ and $\delta_1 := 0.04$, in state $(1, 1)$ at radius $r \le r_2$ (with background dust $\le d^{-3}$ and at most one tight-dust neighbor $\le \frac{1}{13d}$), either $\phi_{\mathrm{tot}} \le 1 - \frac{1}{20 d}$ or $a_2 > \delta_1 t_{\mathrm{loose}} r$, so contracting $r \leftarrow \delta_1 r$ lands in $(2, 0)$.
\item For $d \ge 10$ and $\delta_2 := 0.15$, in state $(0, 2)$ at radius $r \le r_2$, either $\phi_{\mathrm{tot}} \le 0.90$ or $\max(s_+(W_1), s_+(W_2)) > \delta_2 t_{\mathrm{loose}} r$, so contracting $r \leftarrow \delta_2 r$ lands in $(2, 0)$ or $(1, 1)$.
\end{enumerate}
\end{lemma}

\begin{proof}
(a) Rescale $r = 1$ and introduce orthonormal coordinates $(x, z)$ in $\operatorname{span}(n_1, n_2)$ along $e_+ := \frac{n_1 + n_2}{\|n_1 + n_2\|_2}$ and $e_- := \frac{n_1 - n_2}{\|n_1 - n_2\|_2}$. Writing $c_+ := \sqrt{\frac{d-1}{2d}}$ and $c_- := \sqrt{\frac{d+1}{2d}}$, the two half-space inequalities read $c_+ x + c_- z \le s_1$ and $c_+ x - c_- z \le s_2$, which rewrite as
\[
|z - z_0| \le \frac{s_{\mathrm{avg}} - c_+ x}{c_-} =: L(x),
\qquad
z_0 := \frac{s_1 - s_2}{2c_-}.
\]
Crucially, the $z$-midpoint $z_0$ is independent of $x$ and the half-width $L(x)$ depends only on $s_{\mathrm{avg}}$. Integrating out the $(d-2)$ orthogonal coordinates yields the radially decreasing $2$D marginal density $\rho(x, z) = \frac{d}{2\pi}(1 - x^2 - z^2)_+^{(d-2)/2}$. On every $x$-slice, $z \mapsto \rho(x, z)$ is symmetric and unimodal about $z = 0$, so translating $[z_0 - L(x), z_0 + L(x)]$ to $[-L(x), L(x)]$ maximizes every $x$-slice integral (Figure~\ref{fig:p4_netshift}), proving $\phi(W, 1) \le \Phi(s_{\mathrm{avg}})$ where $\Phi(s) := \phi(\{n_1\cdot y \le s,\, n_2\cdot y \le s\}, 1)$.

If $a_2 \le a_1$, then $s_{\mathrm{avg}} \le 0$ and $\Phi(s_{\mathrm{avg}}) \le \Phi(0) = w_d$. For $s > 0$, differentiating $\Phi(s)$ yields the boundary integral over the two symmetric facets $\{n_1\cdot y = s,\, n_2\cdot y \le s\}$ and $\{n_2\cdot y = s,\, n_1\cdot y \le s\}$. In coordinates $(u_1, u_2, u')$ with $n_2 = e_1$, the slice $\{u_1 = s,\, u_2 \le \frac{s(d+1)}{\sqrt{d^2-1}}\}$ splits into $\{u_2 \le 0\}$ (half of the $(d-1)$-slice, contributing $\le \frac{1}{2}C_d$) and $\{0 < u_2 \le s\sqrt{\frac{d+1}{d-1}}\}$ (contributing $\le \frac{\beta_{d-2}}{\beta_d}s\sqrt{\frac{d+1}{d-1}}$). Doubling for both facets gives
\[
\Phi'(s) \le C_d + \frac{d}{\pi}\sqrt{\frac{d+1}{d-1}}\,s.
\]
Integrating on $[0, \frac{a_2 - a_1}{2r}]$ yields \eqref{eq:p4_netshift}.

\begin{figure}[htbp]
\centering
\includegraphics[width=0.82\linewidth]{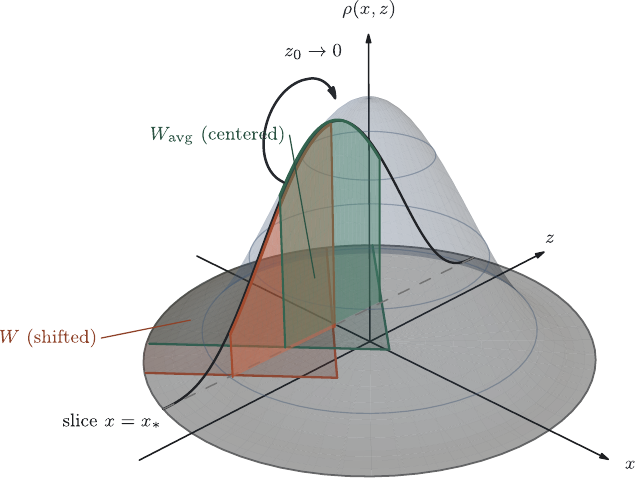}
\caption{Marginal symmetrization in Lemma~\ref{lem:p4_netshift}(a): over $B_2(\mathbf{0}, 1)$, the $2$D marginal density $\rho(x,z)$ is unimodal and symmetric in $z$. On every vertical slice $x = x_*$, translating the shifted wedge $W$ ($z$-midpoint $z_0 \neq 0$) to the centered wedge $W_{\mathrm{avg}}$ ($z_0 \to 0$) preserves the slice width $2L(x_*)$ while sliding it onto the peak.}
\label{fig:p4_netshift}
\end{figure}

(b) Set $R_0 := t_{\mathrm{loose}} r = \frac{2}{\sqrt{d+1}}r$. Inside $\Int(B_d(\mathbf{0}, R_0))$, the active quasi-half-space coincides with a genuine half-space $H_1 = \{h\cdot y \le -c_H\}$ ($c_H \ge 0$, $\|h\|_2 = 1$), the active wedge is $W = \{n_1\cdot y \le -a_1,\; n_2\cdot y \le a_2\}$ ($a_1 \ge 0$), and the reference wedge is $W_0 = \{m_1\cdot y \le 0,\; m_2\cdot y \le 0\}$ ($m_1\cdot m_2 = -1/d$). Assume $a_2 \le \delta_1 R_0$. If $a_2 \le a_1$, then $\phi(W, r) \le w_d$ by (a) and $\phi_{\mathrm{tot}} \le w_d + \frac{1}{2} + w_d + \frac{1}{13d} + \frac{1}{d^3} \le 1 - \frac{1}{\pi d} + \frac{0.087}{d} < 1 - \frac{1}{20d}$ for $d \ge 10$.

Assume therefore $0 \le a_1 < a_2 \le \delta_1 R_0$. Because $\frac{a_2 - a_1}{r} \le \delta_1 t_{\mathrm{loose}} = \frac{0.08}{\sqrt{d+1}}$ and $C_d > \sqrt{\frac{d}{2\pi}}$, \eqref{eq:p4_netshift} gives
\[
\phi(W, r) - w_d
< \left(\frac{1}{2} + \frac{d}{8\pi C_d}\sqrt{\frac{d+1}{d-1}}\cdot\frac{0.08}{\sqrt{d+1}}\right)C_d\frac{a_2 - a_1}{r}
< 0.509\,C_d\frac{a_2 - a_1}{r}.
\]
Meanwhile, on $u \in [0, \delta_1 t_{\mathrm{loose}}]$ we have $(1 - u^2)^{(d-1)/2} \ge 1 - \frac{d-1}{2}\cdot\frac{0.0064}{d+1} > 0.9968$, so
\[
\frac{1}{2} - \phi(H_1, r)
\ge C_d\int_0^{\min(c_H, \delta_1 R_0)/r}(1 - u^2)^{(d-1)/2}\,du
> 0.9968\,C_d\,\frac{\min(c_H, \delta_1 R_0)}{r}.
\]
If $c_H > \delta_1 R_0$, then $\phi(W, r) - w_d < 0.509\,C_d\frac{\delta_1 R_0}{r} < \frac{1}{2} - \phi(H_1, r)$, giving $\phi(H_1, r) + \phi(W, r) < \frac{1}{2} + w_d$ and hence $\phi_{\mathrm{tot}} < 1 - \frac{1}{20d}$.

Suppose now $c_H \le \delta_1 R_0$. Recall the finite-ball Farkas criterion: a finite system $\{u_k\cdot y < b_k\}$ has no solution in $\Int(B_d(\mathbf{0}, R_0))$ if and only if there exist $\lambda_k \ge 0$, not all zero, such that $R_0\|\sum_k \lambda_k u_k\|_2 + \sum_k \lambda_k b_k \le 0$ (by minimax duality on $\inf_{\|y\|_2 \le R_0}\max_k(u_k\cdot y - b_k) \ge 0$). Set $\mathcal{C} := \operatorname{cone}(m_1, m_2)$ and apply this criterion inside $\Int(B_d(\mathbf{0}, R_0))$ to the three pairwise-disjoint pairs:
\begin{enumerate}[label=(\arabic*)]
\item $(W_0, H_1)$: yields $w_H \in \mathcal{C}$ and $e_H \in \R^d$ such that $h = -w_H + e_H$ with $\|e_H\|_2 \le c_H/R_0 \le \delta_1$ (hence $\|w_H\|_2 \le 1 + \delta_1$).
\item $(W_0, W)$: yields $\nu_1, \nu_2 \ge 0$ (with $\nu_1 > 0$ since $a_2 > a_1 \ge 0$ and $\nu_2 a_2 \le \nu_1 a_1$, so $\tau := \nu_2/\nu_1 \in [0, 1)$), $w_W \in \mathcal{C}$, and $e_W \in \R^d$ such that $v := n_1 + \tau n_2 = -w_W + e_W$ with $\|e_W\|_2 \le a_1/R_0 \le \delta_1$ (hence $\|w_W\|_2 \le \|v\|_2 + \delta_1$).
\item $(H_1, W)$: yields $\lambda_0, \lambda_1, \lambda_2 \ge 0$ (not all zero) such that $e_{HW} := \lambda_0 h + \lambda_1 n_1 + \lambda_2 n_2$ obeys
\begin{equation}
\lambda_2 a_2 \le \lambda_0 c_H + \lambda_1 a_1,
\qquad
\|e_{HW}\|_2 \le \frac{\lambda_0 c_H + \lambda_1 a_1}{R_0} \le \delta_1(\lambda_0 + \lambda_1).
\label{eq:p4_farkas_hw}
\end{equation}
\end{enumerate}
Because $m_1\cdot m_2 = -1/d$, any two vectors $w_H, w_W \in \mathcal{C}$ satisfy $w_H\cdot w_W \ge -\frac{1}{d}\|w_H\|_2\|w_W\|_2$. Writing $h\cdot v = -w_H\cdot(-w_W + e_W) + e_H\cdot v = w_H\cdot w_W - w_H\cdot e_W + e_H\cdot v$ and noting $\|v\|_2 = \sqrt{1 - \frac{2\tau}{d} + \tau^2} \le \sqrt{2}$ for all $\tau \in [0, 1)$ gives, for all $d \ge 10$ and $\delta_1 = 0.04$,
\[
h\cdot v \ge -\frac{1}{d}(1 + \delta_1)(\|v\|_2 + \delta_1) - \delta_1(1 + \delta_1) - \delta_1\|v\|_2 > -0.25.
\]
Take the inner product of $\lambda_0 h + \lambda_1 n_1 + \lambda_2 n_2 = e_{HW}$ with $v$, using $n_1\cdot v = 1 - \frac{\tau}{d}$, $n_2\cdot v = \tau - \frac{1}{d}$, and $|e_{HW}\cdot v| \le \delta_1\sqrt{2}(\lambda_0 + \lambda_1) < 0.0566(\lambda_0 + \lambda_1)$:
\begin{equation}
\bigl(1 - \tfrac{\tau}{d} - 0.0566\bigr)\lambda_1 + \bigl(\tau - \tfrac{1}{d}\bigr)\lambda_2
\le (0.25 + 0.0566)\lambda_0 < 0.307\,\lambda_0.
\label{eq:p4_farkas_dot}
\end{equation}
On the other hand, the triangle inequality on \eqref{eq:p4_farkas_hw} gives $(1 - \delta_1)\lambda_0 \le \|\lambda_1 n_1 + \lambda_2 n_2\|_2 + \delta_1\lambda_1$, i.e.,
\begin{equation}
\lambda_0 \le \frac{\sqrt{\lambda_1^2 - \frac{2}{d}\lambda_1\lambda_2 + \lambda_2^2} + \delta_1\lambda_1}{1 - \delta_1}
\le \frac{(1 + \delta_1)\lambda_1 + \lambda_2}{1 - \delta_1}.
\label{eq:p4_farkas_norm}
\end{equation}
If $\lambda_2 = 0$, then \eqref{eq:p4_farkas_norm} gives $\lambda_0 \le \frac{1.04}{0.96}\lambda_1 < 1.084\,\lambda_1$, contradicting \eqref{eq:p4_farkas_dot} since $1 - \frac{1}{10} - 0.0566 = 0.8434 > 0.307(1.084) \approx 0.333$. Thus $\lambda_2 > 0$. Dividing \eqref{eq:p4_farkas_dot}--\eqref{eq:p4_farkas_norm} by $\lambda_2$ (and setting $B := 0.307/0.96 < 0.320$) yields
\[
\bigl(0.8434 - B(1 + \delta_1)\bigr)\frac{\lambda_1}{\lambda_2}
\le B + \frac{1}{d} - \tau \le 0.320 + 0.10 = 0.420,
\]
and since $0.8434 - 0.320(1.04) = 0.5106 > 0.507$, we obtain $\frac{\lambda_1}{\lambda_2} < \frac{0.420}{0.507} < 0.829 < 0.84$. Inserting $\frac{\lambda_1}{\lambda_2} < 0.829$ back into the square-root form of \eqref{eq:p4_farkas_norm} yields
\[
\frac{\lambda_0}{\lambda_2}
\le \frac{\sqrt{0.829^2 + 1} + 0.04(0.829)}{0.96} < 1.388 < 1.39.
\]
Hence \eqref{eq:p4_farkas_hw} gives $a_2 - a_1 \le \frac{\lambda_0}{\lambda_2}c_H + \bigl(\frac{\lambda_1}{\lambda_2} - 1\bigr)a_1 < 1.39\,c_H$, so
\[
\phi(W, r) - w_d < 0.509(1.39)\,C_d\frac{c_H}{r} < 0.708\,C_d\frac{c_H}{r} < 0.9968\,C_d\frac{c_H}{r} < \frac{1}{2} - \phi(H_1, r),
\]
implying $\phi_{\mathrm{tot}} \le 1 - \frac{1}{20d}$.

(c) In state $(0, 2)$, if $\max(s_+(W_1), s_+(W_2)) \le 0.15\,t_{\mathrm{loose}} r$, then
\[
E_d(0.15\,t_{\mathrm{loose}}) < \tfrac{1}{2}(0.44604)(0.30) + \frac{0.09}{4\pi\sqrt{99}} < 0.0685,
\]
so $\phi_{\mathrm{tot}} \le 3w_d + 2(0.0685) + \frac{1}{130} + \frac{1}{1000} < 0.75 + 0.137 + 0.0087 < 0.90$.
\end{proof}

Finally, we eliminate both the $\tilde{\mu}_3 = \Theta(d^{-1})$ contraction loss and the $\epsilon_d = \Theta(d^{-1})$ deficit amplification in state $(0, 3)$ via weighted even-node Chebyshev--Lobatto interpolation.

\begin{lemma}[Weighted even-node Chebyshev interpolation in state $(0, 3)$]
\label{lem:p4_cheb}
For $d \ge 100$, set $m := \lceil 2\ln d\rceil + 1$ ($m \ge 11$), $T := m^2/4$, $\delta_3 := \frac{2\sqrt{m+1}}{e^{3/2}(T - 1)}$, $z_j := \cos\bigl(\frac{(m-j)\pi}{m}\bigr)$, and $t_j := \frac{T+1}{2} + \frac{T-1}{2}z_j \in [1, T]$ ($0 \le j \le m$). Write $z_* := -\frac{T+1}{T-1}$, $\alpha := \operatorname{arccosh}(-z_*) = \ln\frac{m+2}{m-2}$, and for even $j \in \{0, 2, \dots, 2\lfloor m/2\rfloor\}$ ($c_0 = c_m = \frac{1}{2}$, $c_j = 1$ otherwise) define
\[
|\ell_j(z_*)| := c_j\frac{\sqrt{T}\sinh(m\alpha)}{m t_j}, \qquad
S_{\mathrm{CS}} := \sum_{j\text{ even}} t_j\sqrt{|\ell_j(z_*)|}, \qquad
\epsilon_j := \frac{\Delta_0(d)}{2 S_{\mathrm{CS}}}\frac{t_j}{\sqrt{|\ell_j(z_*)|}}.
\]
In state $(0, 3)$ at radius $r_2$, at least one of the following holds:
\begin{enumerate}[label=(\roman*)]
\item $\phi_x(E, r_2) \ge \frac{1}{20 d}$;
\item $\phi_x(E, r_2/t_j) \ge \epsilon_j$ for some even $j \in \{0, 2, \dots, 2\lfloor m/2\rfloor\}$; or
\item $\max_{k\in\{1,2,3\}} s_+(W_k) > \frac{\delta_3}{4}\frac{r_2}{\sqrt{d}}$, so contracting $r_2 \leftarrow \tilde{\mu}_3 r_2$ with $\tilde{\mu}_3 := \frac{\delta_3}{4\sqrt{d}\,t_{\mathrm{loose}}} = \Theta\bigl((\ln d)^{-3/2}\bigr)$ lands in $(1, 2)$, $(2, 1)$, or $(3, 0)$.
\end{enumerate}
\end{lemma}

\begin{proof}
Write the sorted shifts of $W_k$ ($k = 1, 2, 3$) as $(-a_k, b_k)$ ($a_k \ge 0$, $b_k \ge -a_k$), and suppose (iii) fails, so $\max_k b_k \le \frac{\delta_3}{4}\frac{r_2}{\sqrt{d}}$.

\emph{Case 1: Some $a_k > \delta_3\frac{r_2}{\sqrt{d}}$.}
Without loss of generality $a_1 > \delta_3\frac{r_2}{\sqrt{d}}$, so $s_{\mathrm{avg}}(W_1) = \frac{b_1 - a_1}{2} < -\frac{3}{8}\delta_3\frac{r_2}{\sqrt{d}}$. Integrating the slice density bound on $[-\frac{3}{8}\delta_3/\sqrt{d}, 0]$ via Lemma~\ref{lem:p4_netshift}(a) yields $w_d - \phi(W_1, r_2) > 0.363\,\delta_3 C_d/\sqrt{d}$. Meanwhile, by \eqref{eq:p4_netshift}, each of the other two wedges has excess $\phi(W_k, r_2) - w_d \le 0.13\,\delta_3 C_d/\sqrt{d}$ (total $\le 0.26\,\delta_3 C_d/\sqrt{d}$). Hence $\sum_{k=0}^3 \phi(W_k, r_2) < 4w_d$, leaving $\phi_x(E, r_2) > \Delta_0(d) - \eta_{\mathrm{bg}}(d) > \frac{2}{\pi d} - d^{-3} > \frac{1}{20 d}$ and giving (i).

\emph{Case 2: $0 \le a_k, |b_k| \le \delta_3\frac{r_2}{\sqrt{d}}$ for all $k \in \{1, 2, 3\}$.}
Translate $x = \mathbf{0}$. Each wedge $W_k$ is a translate $r_2 v_k + W_k^0$ of a centered $\theta_d$-wedge $W_k^0$, where $v_k$ lies in the $2$-plane normal to the ridge of $W_k$ and satisfies $\|v_k\|_2 \le \frac{\sqrt{a_k^2 + b_k^2 + 2|a_k b_k|/d}}{r_2\sqrt{1 - 1/d^2}} < \frac{2\delta_3}{\sqrt{d}}$ (for $d \ge 100$). Rescaling $y = (r_2/t)(u + t v_k)$ for $t \in (0, T]$ expresses the $4$-wedge empty fraction at radius $r_2/t$ as
\[
f(t) := 1 - \sum_{k=0}^3 \phi(W_k, r_2/t)
= \Delta_0(d) - \sum_{k=1}^3 \iint_{W_k^0} \bigl(\rho(u + t v_k) - \rho(u)\bigr)\,du,
\]
where $\rho(u_1, u_2) := \frac{d}{2\pi}(1 - u_1^2 - u_2^2)_+^{(d-2)/2}$ is the $2$D marginal density of $B_d(\mathbf{0}, 1)$. Because $k := m + 1 \le \frac{d - 4}{4}$ for $d \ge 100$, $\rho \in C^k(\R^2)$ and hence $f \in C^k([0, T])$ with $f(0) = \Delta_0(d)$; moreover, for every $t \in [1, T]$ (in particular at every interpolation node $t_j \in [1, T]$), we have $r_2/t \le r_2 < r_1$, so pairwise interior-disjointness of $W_0, W_1, W_2, W_3$ inside $B_d(\mathbf{0}, r_1)$ gives $f(t) \ge 0$.

\emph{Step 1 (Jacobi--Rodrigues derivative bound).}
By rotational invariance of $\rho$, differentiating $f$ $k$ times yields $|f^{(k)}(t)| \le \sum_{k'=1}^3 \|v_{k'}\|_2^k \iint_{B_2(\mathbf{0}, 1)} |\partial_{u_1}^k \rho(u_1, u_2)|\,du_1 du_2$. Write $\beta := \frac{d-2}{2}$ and $a := \beta - k > 0$. On each horizontal slice $u_2 = y \in (-1, 1)$, put $R := \sqrt{1 - y^2}$ and $u_1 = R s$, so $\rho(u_1, y) = \frac{d}{2\pi}R^{2\beta}(1 - s^2)^\beta$ and $\partial_{u_1}^k\rho(u_1, y) = \frac{d}{2\pi}R^{2\beta - k}\frac{d^k}{ds^k}[(1 - s^2)^\beta]$. By Rodrigues' formula for the Jacobi polynomials $P_k^{(a, a)}$, $\frac{d^k}{ds^k}[(1 - s^2)^\beta] = (-2)^k k!\,(1 - s^2)^a P_k^{(a, a)}(s)$. Applying Cauchy--Schwarz on $s \in (-1, 1)$ with weight $(1 - s^2)^{\pm a/2}$ gives
\[
\left(\int_{-1}^1 \left|\frac{d^k}{ds^k}[(1 - s^2)^\beta]\right|ds\right)^2
\le \underbrace{\left(\int_{-1}^1 (1 - s^2)^a\,ds\right)}_{I_1}
\cdot \underbrace{4^k(k!)^2\int_{-1}^1 (1 - s^2)^a \bigl[P_k^{(a,a)}(s)\bigr]^2\,ds}_{I_2}.
\]
Evaluating $I_1 = 2^{2a+1}\frac{\Gamma(a+1)^2}{\Gamma(2a+2)}$ and the Jacobi $L^2$-norm $I_2 = 4^k k!\frac{2^{2a+1}}{2k+2a+1}\frac{\Gamma(k+a+1)^2}{\Gamma(k+2a+1)}$, integrating $R^{2\beta - k + 1} = (1 - y^2)^{\beta - k/2 + 1/2}$ over $y \in (-1, 1)$ to $J_y = \sqrt{\pi}\frac{\Gamma(\beta - k/2 + 3/2)}{\Gamma(\beta - k/2 + 2)}$, and applying Legendre duplication gives
\[
\iint_{B_2(\mathbf{0}, 1)} |\partial_{u_1}^k \rho(u_1, u_2)|\,du_1 du_2
\le \frac{d}{2\pi}\,J_y\sqrt{I_1 I_2} < \sqrt{2}\,d^{k/2}\sqrt{k!}.
\]
Consequently, using $\|v_{k'}\|_2 < 2\delta_3/\sqrt{d}$ across $k' \in \{1, 2, 3\}$,
\begin{equation}
\sup_{t\in [0, T]} |f^{(m+1)}(t)| \le 3\sqrt{2}\,(2\delta_3)^{m+1}\sqrt{(m+1)!}.
\label{eq:p4_deriv}
\end{equation}

\emph{Step 2 (Even-node Chebyshev--Lobatto interpolation at $t = 0$).}
Under the affine map $z(t) := \frac{2t - (T+1)}{T-1}$ sending $[1, T] \to [-1, 1]$ and $t = 0 \mapsto z_* = -\cosh\alpha$, the nodal polynomial of the Chebyshev--Lobatto points $z_j = \cos(\frac{(m-j)\pi}{m})$ is $\omega(z) := (1 - z^2)U_{m-1}(z)$ (leading coefficient $-2^{m-1}$), which satisfies $\omega(z_*) = (-1)^m\sinh(\alpha)\sinh(m\alpha)$ and $\omega'(z_j) = (-1)^{m-j}m/c_j$. Using $\sinh\alpha = \frac{2\sqrt{T}}{T-1}$ and $t_j = \frac{T-1}{2}(z_j - z_*)$, the Lagrange basis polynomials at $z_*$ satisfy
\begin{align*}
\ell_j(z_*) &= \frac{\omega(z_*)}{(z_* - z_j)\omega'(z_j)}
= (-1)^j c_j\,\frac{\sqrt{T}\sinh(m\alpha)}{m t_j}, \\
\prod_{j=0}^m t_j &= \left(\frac{T - 1}{2}\right)^{m+1}\frac{|\omega(z_*)|}{2^{m-1}}
= 2\sqrt{T}\sinh(m\alpha)\left(\frac{T - 1}{4}\right)^m.
\end{align*}
By Lagrange's interpolation remainder formula at $t = 0$, there exists $\xi \in (0, T)$ such that
\[
\Delta_0(d) = f(0) = \sum_{j=0}^m \ell_j(z_*)\,f(t_j) + \frac{(-1)^{m+1}f^{(m+1)}(\xi)}{(m+1)!}\prod_{j=0}^m t_j.
\]
Because $\operatorname{sgn}(\ell_j(z_*)) = (-1)^j$ and $f(t_j) \ge 0$ for every $j$, dropping all negative odd-$j$ terms and substituting \eqref{eq:p4_deriv} yields
\[
\sum_{j\text{ even}} |\ell_j(z_*)|\,f(t_j)
\ge \Delta_0(d) - 12\sqrt{2}\,\delta_3\sqrt{T}\sinh(m\alpha)\,\frac{(\frac{T-1}{2}\delta_3)^m}{\sqrt{(m+1)!}}.
\]
Since $m\alpha = m\ln\frac{m+2}{m-2}$ decreases monotonically toward $4$ for $m \ge 11$, we have $\sinh(m\alpha) \le \sinh(11\ln\frac{13}{9}) < 28.55 < 29$. Substituting $\frac{T-1}{2}\delta_3 = e^{-3/2}\sqrt{m+1}$ and Stirling's bound $\sqrt{(m+1)!} > (2\pi(m+1))^{1/4}((m+1)/e)^{(m+1)/2}$ shows that the remainder is strictly bounded above by $\frac{8.51}{e^m} < \frac{8.51}{d^2} < \frac{1}{4}\Delta_0(d)$ for all $d \ge 100$.

Finally, by the Lagrange identity $\sum_{j=0}^m \ell_j(z_*) = 1$ and $\sum_{j=0}^m (-1)^j \ell_j(z_*) = (-1)^m T_m(z_*) = \cosh(m\alpha)$ (since $T_m(z_j) = (-1)^{m-j}$ and $T_m(-\cosh\alpha) = (-1)^m\cosh(m\alpha)$ for $z_* < -1$), we have $\sum_{j\text{ even}} |\ell_j(z_*)| = \frac{1 + \cosh(m\alpha)}{2} < 29$. Hence background dust satisfies $\eta_{\mathrm{bg}}(d)\sum_{j\text{ even}}|\ell_j(z_*)| < 29\,d^{-3} < \frac{1}{4}\Delta_0(d)$, so
\[
\sum_{j\text{ even}} |\ell_j(z_*)|\,\phi_x(E, r_2/t_j)
\ge \sum_{j\text{ even}} |\ell_j(z_*)|\,\bigl(f(t_j) - \eta_{\mathrm{bg}}(d)\bigr)
> \frac{1}{2}\Delta_0(d)
= \sum_{j\text{ even}} |\ell_j(z_*)|\,\epsilon_j,
\]
forcing $\phi_x(E, r_2/t_j) \ge \epsilon_j$ for at least one even $j$ and yielding (ii).
\end{proof}

\subsection{Proof of Theorem~\ref{thm:p4_main_d2}}

\begin{proof}[Proof of Theorem~\ref{thm:p4_main_d2}]
For $4 \le d \le 99$, Proposition~\ref{prop:p4_d6} directly gives $\kappa_d \ge \frac{10^{-16}}{d^6\ln(2.5 d)} > \frac{10^{-21}}{d^2(\ln(e d))^5}$, along with the $50$-digit interval-certified bounds for $d = 4, 5, 6$.

Now let $d \ge 100$. Retain $r_1 = \frac{1}{650 d^2}$, $\eta = \frac{1}{d-1}$, $\tau = 2(6.6)r_1$, and $\rho = 3(6.6)r_1$ from Proposition~\ref{prop:p4_d6} (so $g_{\mathrm{ratio}} > 0.19\,d^4$), and start the state-tree descent at $r_2 = \lambda_d r_1 = \frac{1}{52000\,d^2\sqrt{\ln d}}$ with background dust $\eta_{\mathrm{bg}}(d) \le d^{-3}$ (Lemma~\ref{lem:p4_dust_mult}(a)) and universal Tonelli multiplicity $m_t \le 5$ across every terminal radius $v_t \in (0, r_2]$ (Lemma~\ref{lem:p4_dust_mult}(b)). Replace the $(0, 3)$ transition of Proposition~\ref{prop:p4_descent} by Lemma~\ref{lem:p4_cheb}, and replace the $(1, 1)$ and $(0, 2)$ transitions by Lemma~\ref{lem:p4_netshift}(b)--(c) (using constant contractions $\delta_1 = 0.04$ and $\delta_2 = 0.15$). Because $t_{\mathrm{loose}} = \frac{2}{\sqrt{d+1}}$ and $t_{\mathrm{tight}} = \sqrt{\frac{2\ln(2.5 d)}{d+1}}$, the remaining pruning contractions satisfy $\tilde{\beta}_{2b}^{\mathrm{loose}} = \Theta(1)$ and $\tilde{\beta}_{2a}, \tilde{\beta}_{2b}^{\mathrm{tight}} = \Theta((\ln d)^{-1/2})$, while $\tilde{\mu}_3 = \Theta((\ln d)^{-3/2})$.

The terminal leaves of the upgraded state tree fall into two groups, and we bound the contribution of each to the Tonelli denominator.
\begin{enumerate}[label=(\arabic*)]
\item \emph{Even-node Chebyshev branches from $(0, 3)$:} By definition of $\epsilon_j = \frac{\Delta_0(d)}{2S_{\mathrm{CS}}}\frac{t_j}{\sqrt{|\ell_j(z_*)|}}$ in Lemma~\ref{lem:p4_cheb}, their combined Tonelli denominator is exact:
\[
\sum_{j\text{ even}} \frac{5}{\epsilon_j (r_2/t_j)^2}
= \frac{10 S_{\mathrm{CS}}}{\Delta_0(d)\,r_2^2}\sum_{j\text{ even}} t_j\sqrt{|\ell_j(z_*)|}
= \frac{10 S_{\mathrm{CS}}^2}{\Delta_0(d)\,r_2^2}.
\]
Applying Cauchy--Schwarz to $S_{\mathrm{CS}} = \sum_{j\text{ even}}\sqrt{t_j}\cdot\sqrt{t_j|\ell_j(z_*)|}$ with $t_j \le T = m^2/4$ and $\sum_{j\text{ even}} t_j|\ell_j(z_*)| \le \frac{m+2}{2}\frac{\sqrt{T}\sinh(m\alpha)}{m} < 8(m+2)$ yields $\frac{10 S_{\mathrm{CS}}^2}{\Delta_0(d)\,r_2^2} \le \frac{5\pi d\,m^2(m+2)^2}{r_2^2} = \mathcal{O}\bigl(d^5(\ln d)^5\bigr)$.
\item \emph{The $21$ remaining terminal branches:} Every non-Chebyshev leaf terminates either with $\epsilon_d = \frac{1}{20d}$ at radius at least $\tilde{\mu}_3\tilde{\beta}_{2a}\delta_2 r_2 = \Omega(d^{-2}(\ln d)^{-5/2})$ (contributing $\mathcal{O}(d^5(\ln d)^5)$), or with $\epsilon_{\mathrm{big}} > 0.19$ at the deepest leaf $(0,3)\to(1,2)\to(0,2)\to(1,1)\to(2,0)\to(1,0)$ of radius
\[
v_{\min} = \tilde{\mu}_3\,\tilde{\beta}_{2a}\,\delta_2\,\delta_1\,\tilde{\beta}_{2b}^{\mathrm{loose}}\,r_2
= \Omega\bigl(d^{-2}(\ln d)^{-5/2}\bigr),
\]
also contributing $\mathcal{O}(d^4(\ln d)^5)$. Summing all $21$ branches explicitly (verified in $50$-digit interval arithmetic by the scripts archived at \CodeRepoURL) bounds the total Tonelli denominator by $5.382 \times 10^{20}\,d^5(\ln(e d))^5$.
\end{enumerate}
Substituting into $\kappa_d = 2\pi g_{\mathrm{ratio}}/\bigl(d\sum_t m_t/(\epsilon_t v_t^2)\bigr)$ with $g_{\mathrm{ratio}} > 0.19\,d^4$ yields
\[
\kappa_d \ge \frac{2.20 \times 10^{-21}}{d^2(\ln(e d))^5} > \frac{10^{-21}}{d^2(\ln(e d))^5}
\]
uniformly for all $d \ge 100$, together with the $50$-digit interval bounds for $d \in \{100, 200, 500,\allowbreak 1000, 5000\}$.
\end{proof}

\section{Higher-Codimension Obstructions, \texorpdfstring{$2$}{2}-Shell Clusters, and Open Problems}
\label{sec:p4_barriers}

In the codimension-$2$ ridge-local framework of Theorem~\ref{thm:p4_main_d2}, the quantities $g_{\mathrm{ratio}} = \Theta(d^4)$, $r_1 = \Theta(d^{-2})$, and $\Delta_0(d) = \Theta(d^{-1})$ determine the polynomial rate $\Theta(d^{-2})$. We first show that probing faces of higher codimension $k \ge 3$ strictly worsens the exponent. We then construct an explicit $2$-shell reflection cluster, which serves as a test case for macroscopic arguments.

\begin{proposition}[Codimension-$k$ skeleton ball-probe obstruction ($k \ge 3$)]
\label{prop:p4_codim_k}
Let $\alpha_{d,k}$ denote the normalized internal solid angle of $\Delta^d$ at a $(d-k)$-face ($2 \le k \le d$).
\begin{enumerate}[label=(\alph*)]
\item For $k = o(d^{1/2})$, $\alpha_{d,k} = 2^{-k}\bigl(1 - \frac{k(k-1)}{\pi d} + \mathcal{O}(k^4 d^{-2})\bigr)$; for $k = c\sqrt{d}$ ($c > 0$ fixed), $\alpha_{d,k} = (1 + o(1))\,2^{-k}e^{-c^2/\pi}$.
\item Combining one internal cone of each codimension $1, \dots, k-1$ together with two of codimension $k$ leaves solid-angle deficit at most $\frac{4}{\pi d} + \mathcal{O}(k^4 d^{-2})$ uniformly for $k = o(d^{1/2})$.
\item Balancing the $(d-k)$-tube volume against Steiner exclusion of $\operatorname{Sk}_{d-k-1}(\Delta^d)$ forces probe radius $r_1 = \mathcal{O}(d^{-2})$; under Tonelli averaging, the slice ratio $\beta_{d-k}/(\beta_d v_t^k) \asymp d^{k/2}/v_t^k$ caps the achievable rate at $\kappa_d^{(k)} = \mathcal{O}(d^{-1 - k/2})$, strictly worse than $k = 2$ for every $k \ge 3$.
\end{enumerate}
\end{proposition}

\begin{proof}
(a) At a $(d-k)$-face, the $k$ outward facet normals have Gram matrix $\Sigma(-1/d)$ where $\Sigma(\rho) := (1-\rho)I_k + \rho\one_k\one_k^T$. Hence $\alpha_{d,k} = \Phi_k(\rho)\big|_{\rho = -1/d}$ where $\Phi_k(\rho) := \mathbb{P}_{Z\sim\mathcal{N}(0,\Sigma(\rho))}(Z_1 \le 0, \dots, Z_k \le 0)$. By Plackett's differential identity~\cite{Plackett1954},
\[
\frac{d\Phi_k}{d\rho}
= \binom{k}{2}\cdot\frac{1}{2\pi\sqrt{1 - \rho^2}}\,\mathbb{P}\bigl(Z_3 \le 0, \dots, Z_k \le 0 \mid Z_1 = Z_2 = 0\bigr).
\]
At $\rho = 0$, $\Phi_k(0) = 2^{-k}$ and $\Phi'_k(0) = \frac{k(k-1)}{2\pi}2^{-(k-2)} = 2^{-k}\frac{2k(k-1)}{\pi}$, while differentiating once more bounds $|\Phi''_k(\rho)| = \mathcal{O}(k^4 2^{-k})$ uniformly on $[-1/d, 0]$, yielding $\alpha_{d,k} = 2^{-k}(1 - \frac{k(k-1)}{\pi d} + \mathcal{O}(k^4 d^{-2}))$ for $k = o(d^{1/2})$. For $k = c\sqrt{d}$, realize $Z_j = X_j - \bar{X}$ with $X_1, \dots, X_{d+1} \stackrel{\mathrm{i.i.d.}}{\sim} \mathcal{N}(0, 1)$ and $\bar{X} = \frac{1}{d+1}\sum_{i=1}^{d+1} X_i$; conditioning on $\sum_{i=1}^{d+1} X_i = 0$ via the local central limit theorem gives $\alpha_{d,k} = 2^{-k}\frac{p_S(0 \mid X_1,\dots,X_k \le 0)}{p_S(0)}$ where $S = \sum_{i=1}^{d+1} X_i$. Because $\sum_{j=1}^k X_j$ conditioned on $X_1,\dots,X_k \le 0$ has mean $-k\sqrt{2/\pi} = -c\sqrt{2d/\pi}$ and variance $k(1 - 2/\pi) = o(d)$, the density ratio evaluates to $(1 + o(1))\exp\bigl(-\frac{2c^2 d/\pi}{2d}\bigr) = (1 + o(1))e^{-c^2/\pi}$.

(b) Summing $\sum_{j=1}^{k-1} \alpha_{d,j} + 2\alpha_{d,k}$ uses $\sum_{j=1}^{k-1} 2^{-j} + 2\cdot 2^{-k} = 1$ and $\sum_{j=2}^{k-1} j(j-1)2^{-j} + 2k(k-1)2^{-k} < \sum_{j=2}^\infty j(j-1)2^{-j} = 4$, leaving angular deficit at most $\frac{4}{\pi d} + \mathcal{O}(k^4 d^{-2})$.

(c) For a $(d-k)$-face tube of radius $\tau$, $\binom{d+1}{k}\vol_{d-k}(\Delta^{d-k})/\vol_d(\Delta^d) \asymp d^{2k}$ gives $V_{\mathrm{good}}^{(k)} \asymp \alpha_{d,k}\tau^k d^{2k}$, while Steiner exclusion of $\operatorname{Sk}_{d-k-1}(\Delta^d)$ scales as $V_{\mathrm{bad}}^{(k)}(\rho) \asymp \rho^{k+1} d^{2k+2}$, forcing $r_1 = \mathcal{O}(d^{-2})$ (and $\tau \asymp r_1$). Under Tonelli averaging, $\kappa_d^{(k)} \le \frac{g_{\mathrm{ratio}}^{(k)}\,\epsilon^{(k)} v_t^k}{\beta_{d-k}/\beta_d} \asymp \frac{d^{2k}\cdot d^{-1}\cdot d^{-2k}}{d^{k/2}} = d^{-1 - k/2}$, strictly worse than $k = 2$ for every $k \ge 3$.
\end{proof}

\begin{figure}[htbp]
\centering
\begin{minipage}[t]{0.48\linewidth}
  \centering
  \includegraphics[width=\linewidth]{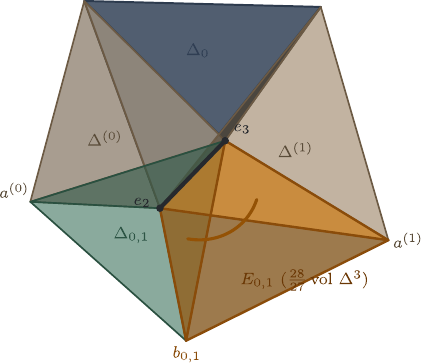}
  \par\smallskip
  {\footnotesize (a) Exact $d = 3$ ridge pinwheel around $e_2 e_3$}
\end{minipage}\hfill
\begin{minipage}[t]{0.48\linewidth}
  \centering
  \includegraphics[width=\linewidth]{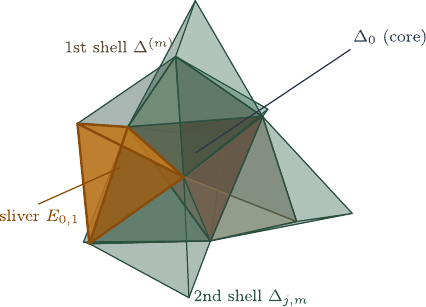}
  \par\smallskip
  {\footnotesize (b) Full $11$-simplex $2$-shell cluster $\mathcal{C}_2$}
\end{minipage}
\caption{Isometric $\R^3$ embeddings of the $2$-shell reflection cluster $\mathcal{C}_2$ of Proposition~\ref{prop:p4_2shell} ($d = 3$): (a) close-up around the shared ridge $e_2 e_3$ showing $\Delta_0, \Delta^{(0)}, \Delta^{(1)}, \Delta_{0,1}$ and the residual sliver $E_{0,1}$ ($77.88^\circ$ angular gap, volume $\frac{28}{27}\vol_3(\Delta^3)$); (b) the complete $11$-simplex cluster ($1 + 4 + 6$ simplices) with $E_{0,1}$ highlighted.}
\label{fig:p4_2shell}
\end{figure}

\begin{proposition}[Explicit $\frac{d^2+3d+4}{2}$-simplex $2$-shell cluster $\mathcal{C}_2$]
\label{prop:p4_2shell}
In $H_1 = \{y \in \R^{d+1} : \sum_{i=0}^d y_i = 1\}$ ($d \ge 3$), let $\Delta_0 = \conv(e_0, \dots, e_d)$, let $\Delta^{(m)} = \conv(\{a^{(m)}\}\cup\{e_k : k \neq m\})$ ($a^{(m)} := -e_m + \frac{2}{d}\sum_{i\neq m} e_i$) be its $d + 1$ facet reflections, and for $0 \le j < m \le d$ let $\Delta_{j,m} := \conv(\{a^{(j)}, b_{j,m}\}\cup\{e_k : k \neq j, m\})$ be the reflection of $\Delta^{(j)}$ across the facet $G_{j,m} = \{y \in \Delta^{(j)} : y_m + \frac{2}{d}y_j = 0\}$, where
\[
b_{j,m} := -\frac{2}{d}e_j + \left(-1 + \frac{4}{d^2}\right)e_m + \left(\frac{2}{d} + \frac{4}{d^2}\right)\sum_{k \neq j,m} e_k.
\]
Then:
\begin{enumerate}[label=(\alph*)]
\item The $N_2(d) = 1 + (d+1) + \binom{d+1}{2} = \frac{d^2+3d+4}{2}$ congruent simplices $\mathcal{C}_2 := \{\Delta_0\} \cup \{\Delta^{(m)}\} \cup \{\Delta_{j,m}\}$ are pairwise interior-disjoint.
\item The $\binom{d+1}{2}$ residual slivers $E_{j,m} := \conv(\{a^{(m)}, b_{j,m}\}\cup\{e_k : k \neq j, m\})$ are pairwise interior-disjoint, interior-disjoint from $\bigcup_{\mathcal{C}_2}\Delta$, and each has exact volume
\[
\vol_d(E_{j,m}) = \frac{4(d^2 - 2)}{d^3}\vol_d(\Delta^d)
\]
(amortizing to $\mathcal{O}(1/d)\vol_d(\Delta^d)$ per simplex; Figure~\ref{fig:p4_2shell}).
\item Every point in $\bigcup_{\mathcal{C}_2}\Delta$ has at most two negative coordinates, leaving every open codimension-$3$ octant $\{y \in H_1 : y_i < 0,\; y_j < 0,\; y_k < 0\}$ empty.
\end{enumerate}
\end{proposition}

\begin{proof}
(a) Direct verification gives $\|b_{j,m} - e_k\|_2^2 = \|b_{j,m} - a^{(j)}\|_2^2 = 2$, confirming congruence. Checking vertex values shows $y_m + \frac{2}{d}y_j \le 0$ and $y_j + \frac{2}{d}y_m \le 0$ on $\Delta_{j,m}$, while $y_m + \frac{2}{d}y_j \ge 0$ on $\Delta_0$ and $\Delta^{(j)}$, $y_j + \frac{2}{d}y_m \ge 0$ on $\Delta^{(m)}$, and $y_r \le 0$ on $\Delta^{(r)}$ versus $y_r \ge 0$ on $\Delta_{j,m}$ for $r \notin \{j, m\}$, separating every $\Delta_{j,m}$ from $\Delta_0$ and all $\Delta^{(r)}$. For two distinct second-shell simplices $\Delta_{j,m}$ and $\Delta_{p,q}$ ($j < m$, $p < q$), up to swapping pairs all four index configurations separate cleanly via linear functionals:
\begin{itemize}
\item $j = p$, $m < q$: $y_q + \frac{2}{d}y_j \ge 0$ on $\Delta_{j,m}$ and $\le 0$ on $\Delta_{j,q}$;
\item $m = p$ ($j < m < q$): $y_q + \frac{2}{d}y_m \ge 0$ on $\Delta_{j,m}$ and $\le 0$ on $\Delta_{m,q}$;
\item $m = q$ ($j < p < m$) or $\{j, m\} \cap \{p, q\} = \emptyset$: $y_j - y_p \le 0$ on $\Delta_{j,m}$ and $\ge 0$ on $\Delta_{p,q}$.
\end{itemize}

(b) The linear functional $\ell(y) := -\frac{d^2 - 4}{2d}y_j + y_m$ vanishes on the shared facet $\conv(\{b_{j,m}\}\cup\{e_k : k \neq j, m\})$ with $\ell(a^{(j)}) = \frac{d}{2} > 0 > -2 + \frac{4}{d^2} = \ell(a^{(m)})$, separating $\Delta_{j,m}$ from $E_{j,m}$. Similarly, $f(y) := y_j + \frac{2}{d}y_m$ vanishes on $\conv(\{a^{(m)}\}\cup\{e_k : k \neq j, m\})$ with $f(e_j) = 1 > 0 > -\frac{4(d^2 - 2)}{d^3} = f(b_{j,m})$, separating $E_{j,m}$ from $\Delta^{(m)}$ and giving the exact altitude ratio
\[
\frac{\vol_d(E_{j,m})}{\vol_d(\Delta^{(m)})} = \frac{|f(b_{j,m})|}{|f(e_j)|} = \frac{4(d^2 - 2)}{d^3}.
\]
Pairwise separation of $E_{j,m}$ from other slivers $E_{p,q}$ and from $\Delta_{p,q}$ follows by the same linear functionals: $y_m = 0$ when $m \notin \{p, q\}$, $y_j - y_p = 0$ when $m = q$, and $y_q + \frac{2}{d}y_m = 0$ when $m = p$. Part~(c) is immediate from the coordinate signs of $e_k, a^{(m)}, b_{j,m}$.
\end{proof}

\begin{remark}[Macroscopic barriers and open problems toward $\limsup_{d\to\infty}\delta_{\mathrm{cong}}(\Delta^d) < 1$]
Theorem~\ref{thm:p4_main_d2} and Proposition~\ref{prop:p4_codim_k} show that, within our method, purely local probes of the skeleton cannot give a deficit larger than $\kappa_d = \Theta(d^{-2})$, which tends to $0$ as $d \to \infty$. A proof that $\limsup_{d\to\infty}\delta_{\mathrm{cong}}(\Delta^d) < 1$ would therefore require a macroscopic argument. We record three obstructions to natural approaches.
\begin{enumerate}[label=(\arabic*)]
\item \emph{Dilated-halo / Kuhn orthoscheme filter:} Two disjoint congruent simplices dilated by $\alpha > 1$ about their centroids obey $\vol_d((\alpha\Delta_1)\cap(\alpha\Delta_2))/\vol_d(\alpha\Delta^d) < 2(1 - e^{-(1-1/\alpha)})$, an inequality also satisfied by congruent Kuhn orthoschemes (which tile $\R^d$ at density $1$), ruling out pairwise centroid-halo arguments.
\item \emph{Single-cell Vorono\"i tightness:} Inside the $1$-shell star $\{\Delta_0, \Delta^{(0)}, \dots, \Delta^{(d)}\}$, reflection symmetry forces the Vorono\"i cell of $\Delta_0$ (under Euclidean, gauge, or centroid distance) to equal $\Delta_0$ with zero void, ruling out single-cell Vorono\"i bounds.
\item \emph{Radial $E(d)$ Cohn--Elkies obstruction:} For even $d \ge 4$, taking $S \in \mathrm{SO}(d)$ with $\tr S = 0$ (diagonal $\pm 1$ blocks, plus one $90^\circ$ rotation block when $d \equiv 2 \pmod 4$) gives $r_{\mathrm{in}}(K_d - S K_d) < 4/d$, collapsing any odd-power radial ansatz $f_0(\|x\|_2) + \sum (\tr R)^{2k-1} f_{2k-1}(\|x\|_2)$ back to the Steinhagen $\mathcal{O}(1/d)$ inradius barrier. In dimension $3$, numerical tests with $T_d$-equivariant Stein-separable kernels including the degree-$0$ spin-$3$ octupole tensor $T^{(0)}_{ijk} = |\epsilon_{ijk}|$ ($\ell \in \{0, 1, 3\}$) do evade the radial barrier (dropping the zero-violation $\mathrm{SE}(3)$ bound from $2.579$ to $1.0493$ at degree $\le 4/5$, and reaching $0.6816$ on $\{I, R_{\mathrm{anti}}\}$), while identifying twisted-rotation bottlenecks that require higher non-zonal harmonics $\ell \in \{0, 1, 3, 4, 5, 6\}$.
\end{enumerate}
These obstructions suggest three directions for deciding whether $\limsup_{d\to\infty}\delta_{\mathrm{cong}}(\Delta^d) < 1$: packings of the vertex links on $S^{d-1}$, averaged Vorono\"i decompositions over several shells (with $\mathcal{C}_2$ of Proposition~\ref{prop:p4_2shell} as a benchmark), and non-radial Fourier kernels on $E(d)$ that couple the facets. A second problem is to classify the non-tiling convex $d$-polytopes $K$ with $\Delta_{\mathrm{loc}}(K; R) = 0$ at every ridge $R$. For such polytopes, any obstruction to tiling must come from faces of codimension at least $3$ or from global considerations.
\end{remark}

\section*{Declarations}

\paragraph{Data and Code Availability.}
All verification scripts, certificate files, and accompanying Lean~4 formalizations supporting the findings of this paper are archived at \CodeRepoURL. In particular, the main quantitative theorems are backed by \path{general_upper_bound/certify_d6_theorem.py} (Proposition~\ref{prop:p4_d6}), \path{general_upper_bound/certify_multiradius_sphere_d456.py} and \path{multiradius_sphere_d456_cert.json} (Theorem~\ref{thm:p4_multiradius_d456}), and \path{general_upper_bound/certify_d2_polylog_theorem.py} and \path{d2_polylog_cert.json} (Theorem~\ref{thm:p4_main_d2}), together with Lean~4 modules \path{lean/SimplexPacking/GeneralCongruent.lean} and \path{lean/SimplexPacking/M29AuditCores.lean}.

\paragraph{Competing Interests.}
The authors declare no competing interests.

\bibliographystyle{plain}
\bibliography{references}

\end{document}